\documentclass[a4paper,11pt]{article}
\pdfoutput=1
\usepackage{jcappubmod}

\usepackage[T1]{fontenc} 

\usepackage{graphicx}	
\usepackage{amsmath}	
\usepackage{amssymb}	
\usepackage{nicefrac}
\usepackage[outline]{contour}
\usepackage[normalem]{ulem}
\usepackage{newtxtext,newtxmath}
\usepackage{tikz}
\usepackage{xfrac}
\usepackage{bbold}
\usepackage{slashed}
\usepackage{textcomp}  
\usepackage{scalerel}  
\usepackage{orcidlink}
\usepackage{booktabs}
\usepackage{pifont}
\usepackage{fontawesome5}
\usepackage{xcolor}
\usepackage{pifont}

\newcommand{\cmark}{\textcolor{green!60!black}{\ding{51}}}
\newcommand{\xmark}{\textcolor{red!80!black}{\ding{55}}}

\RequirePackage{silence}
\usepackage{hyperref}

\definecolor{darkgreen}{rgb}{0,0.7,0}
\definecolor{mblue}{rgb}{0,0.4,0.9}

\usetikzlibrary{shadows.blur}
\usetikzlibrary{shapes.symbols}
\usetikzlibrary{positioning, shapes.geometric}

\newcommand*\colourcheck[1]{%
  \expandafter\newcommand\csname #1check\endcsname{\textcolor{#1}{\ding{52}}}%
}
\newcommand*\colourcross[1]{%
  \expandafter\newcommand\csname #1cross\endcsname{\textcolor{#1}{\ding{55}}}%
}
\newcommand*\colourtilde[1]{%
  \expandafter\newcommand\csname #1tilde\endcsname{\textcolor{#1}{{\LARGE \bf \textasciitilde}}}%
}
\colourtilde{orange}
\colourcheck{green}
\colourcross{red}

\providecommand{\dd}{\ensuremath{{\rm d}}}

\newcommand{\fett}[1]{\boldsymbol{#1}}
\newcommand{\be}{\begin{equation}}
\newcommand{\ee}{\end{equation}}

\newcommand{\nabx}{\fett \nabla_{\text{\fontsize{6}{6} \!\!$\fett x$}}}
\newcommand{\nabq}{\fett \nabla_{\fett q}}

\newcommand{\fr}{f_{\rm{r0}}}
\newcommand{\fk}{f_{\rm{k0}}}
\newcommand{\DE}{\text{\tiny DE}}

\newcommand{\pD}{\partial_{\text{\fontsize{7}{7}\selectfont\it D}}}

\newcommand{\BF}{\textsc{BullFrog}}

\newcommand{\twoLPT}{{{\text{\fontsize{6}{6}\selectfont ${\rm 2LPT}$}}}}

\newcommand{\fastpm}{\textsc{FastPM}}

\def\({\left(}
\def\){\right)}
\def\[{\left[}
\def\]{\right]}
\def\<{\left\langle}

\makeatletter
\newcommand{\github}[1]{%
   \href{#1}{\faGithubSquare}%
}
\makeatother

\newsavebox\MBox

\makeatletter\def\Hy@Warning#1{}\makeatother

\contourlength{0.4pt} 
\contournumber{10} 

\title{The \BF\ time integrator beyond \contour{black}{$\Lambda$}CDM: \\radiation, curvature, and dynamical dark energy}

\author[\orcidlink{0009-0000-3995-4731}\,a,b]{Szymon Juszczak,}
\author[\orcidlink{0000-0001-5947-9376}\,c,\star]{Cornelius Rampf,}
\author[\orcidlink{0000-0002-3741-179X}\,d,e]{Florian List}
\author[\orcidlink{0000-0001-9440-1152}\,b,f]{and Oliver Hahn}

\note[$\star$]{Corresponding author.}

\affiliation[a]{\it Fakult\"at f\"ur Physik, Universit\"at Bielefeld,  Postfach 100131, 33501 Bielefeld, Germany}

\affiliation[b]{\it Department of Astrophysics, University of Vienna,  T\"{u}rkenschanzstra{\ss}e 17, 1180 Vienna, Austria}

\affiliation[c]{\it Division of Theoretical Physics, Ru\dj er Bo\v{s}kovi\'c Institute,  Bijeni\v{c}ka cesta 54, 10000 Zagreb, Croatia}

\affiliation[d]{\it Feyer,  Maria-von-Linden-Straße 1, 72076 T\"ubingen, Germany}

\affiliation[e]{\it Max Planck Institute for Astrophysics, Karl-Schwarzschild-Str. 1,
85748 Garching, Germany}

\affiliation[f]{\it Department of Mathematics, University of Vienna,  Oskar-Morgenstern-Platz 1, 1090 Vienna, Austria}

\emailAdd{szymon.juszczak@uni-bielefeld.de}
\emailAdd{cornelius.stefan.rampf@irb.hr} 
\emailAdd{florian.list@feyer.ai}
\emailAdd{oliver.hahn@univie.ac.at}

\abstract{\textsc{BullFrog} is a second-order accurate ``fast'' leapfrog integrator for cosmic $N$-body simulations that yields highly accurate results on mildly nonlinear scales with only a few time steps. Its performance stems from incorporating analytical insights from second-order Lagrangian perturbation theory (2LPT), which is achieved without requiring the explicit computation of 2LPT spatial fields. The integrator was recently introduced assuming a standard $\Lambda$CDM model. Here, we show that \textsc{BullFrog}, and growing-mode $n$LPT in general, can be extended to more general background cosmologies, including radiation, spatial curvature, and dynamical dark energy. We demonstrate that \textsc{BullFrog} can be initialised directly at time zero even in the nontrivial case of nonzero radiation content, thereby making it the first $N$-body integrator capable of doing so. The consistent treatment of background radiation is also an important ingredient of relativistic backscaling techniques and a prerequisite for future extensions of \BF, such as the inclusion of massive neutrinos. The publicly available \texttt{Disco-DJ} code, which provides a differentiable $N$-body simulator for cosmological inference, has been updated to include the implementation of \BF\ beyond~$\Lambda$CDM.~\href{https://github.com/cosmo-sims/DISCO-DJ}{\faGithubSquare}
}


\subheader{
\footnotesize
\vspace*{-3.7em}
\begin{flushright}
\textsc{RBI-ThPhys-2026-38}
\end{flushright}
}

\begin{document}
\maketitle
\flushbottom

\section{Introduction}

Cosmological $N$-body simulations \cite{2022LRCA....8....1A} are the principal tool for studying the information-rich nonlinear regime of the cosmic large-scale structure (LSS). By evolving a large set of $N$ tracer particles under their mutual gravitational interactions, these simulations aim to solve for the continuous Vlasov--Poisson description for collisionless and initially cold dark matter~\cite{Rampf:2021rqu}. Numerically, this involves integrating the corresponding equations of motion in time, while computing the gravitational force field through a suitable spatial discretisation. Determining the force field constitutes the computational bottleneck, with a cost that typically scales as ${\cal{O}}(N\log N)$ with the number of tracer particles. Since each discretised time step of such a simulation requires at least one force evaluation, reducing the number of steps is a key strategy for accelerating such simulations. This is particularly important, as accurately resolving the vast range of spatial scales probed by upcoming galaxy and radio surveys~\cite{LSST:2008ijt, Racca:2016qpi, Weltman:2018zrl, 2020arXiv200304962Xv2, 2021MNRAS.507.1746E} can require $10^{12}$ or more tracer particles~\cite{Habib:2014uxa, Potter:2016ttn, Maksimova:2021ynf, Ishiyama:2020vao, Villaescusa-Navarro:2019bje, CAMELS:2020cof}.

In recent years, various techniques have been developed to alleviate the computational cost of such simulations, notably by employing refined temporal integrators that achieve a target accuracy in various observables with substantially fewer time steps~\cite{2013JCAP...06..036T,Howlett:2015hfa,2016MNRAS.463.2273F,2021JCAP...01..016B,List:2023jxz, List:2023kbb,Rampf:2024uvj, Bartlett:2024cra,Aubin:2026awn} (see e.g.\ refs.\ \cite{Chartier:2020pmu, Kokron:2021xgh, Chartier:2021frd,Arico__2022} for other approaches). In this paper, we focus specifically on avenues related to the \textsc{FastPM}~\cite{2016MNRAS.463.2273F} and \textsc{BullFrog} integrators~\cite{Rampf:2024uvj}, where analytical insights from first and second-order Lagrangian perturbation theory (LPT) are incorporated at each time step, respectively, notably achieved without computing LPT spatial fields. \textsc{FastPM} and \textsc{BullFrog} are both second-order accurate and belong to the class of so-called {\it $D$-time integrators} (denoted $\mathit\Pi$ integrators in~\cite{List:2023jxz, List:2023kbb}), in which the leapfrog scheme does not employ canonical variables (\textsc{FastPM} nonetheless remains symplectic in the canonical variables, since its $D$-time-formulation corresponds to a time-dependent rescaling of the momentum). Instead, the momentum is defined as the rate of change in particle positions with respect to the linear growth time~$D=D_+$ of linear density fluctuations in $\Lambda$CDM. 

The idea behind employing $D$ as a time variable is that much of the large-scale evolution of the LSS is well captured by the perturbative growth of LPT displacements. The growth factor $D$ acts as a clock for structure formation, and by incorporating this growth into the time-stepping scheme, the integrator effectively anticipates the gravitational dynamics on scales where LPT provides an accurate description. Importantly, the discussed $D$-time integrators converge towards the exact solution as the number of time steps increases, even at late times and on small spatial scales where LPT loses its predictive power. This is so since $D$-time integrators --- just like standard leapfrog schemes --- determine the gravitational force from the current particle positions using a Poisson solver, thereby automatically deviating from the LPT solution in the non-perturbative regime of the~LSS.

Although originally developed for $\Lambda$CDM, in this paper we show that both \textsc{FastPM} and \textsc{BullFrog} can straightforwardly accommodate departures from the standard cosmological model. We focus specifically on modifications at the background level of the so-called $kr$DDE model, allowing for non-zero spatial curvature ($k$), radiation ($r$) and a dynamical dark energy (DDE) component. Conceptually, the beyond-$\Lambda$CDM footprint enters directly when constructing the $D$-time integrators, since the linear growth time $D$ is governed by an ordinary differential equation (ODE) that depends on the cosmological background. Incorporating this footprint turns out to be straightforward, but selecting growing-mode solutions for the growth functions requires special care in the presence of even a tiny but non-vanishing radiation component. The appropriate initial data enable both \BF\ and LPT to be initialised directly at the Big Bang.

\begin{figure}[t]
    \centering
    \includegraphics[width=1.0\linewidth]{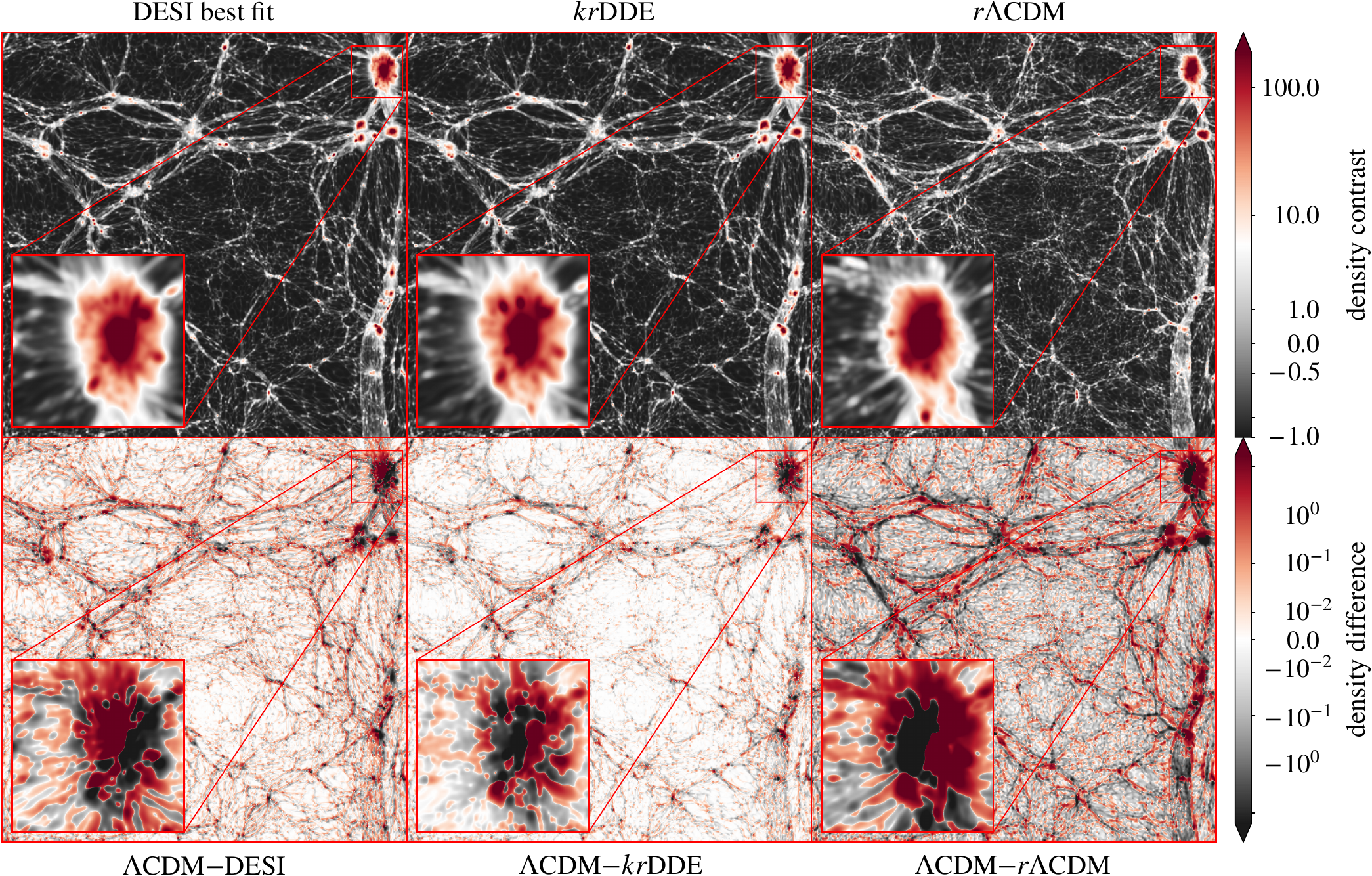}
    \caption{Illustration of slices through today's density field obtained for various background models, including the DESI best-fit dynamical dark-energy cosmology without curvature and radiation (\autoref{tab:models}; see below for implementation details and for quantitative results). The simulation employed the updated \textsc{BullFrog} integrator with 200 steps for a $(40\,h^{-1}{\rm Mpc})^3$ box containing $512^3$ particles.
    The thickness of the displayed slices is $0.23\,h^{-1}{\rm Mpc}$.
    For the final density visualisation, discreteness effects were reduced using eightfold sheet-based interpolation (see ref.~\cite{List:2023kbb}). The upper panels show the density contrast
     for the respective cosmologies, while the lower panels display the corresponding density differences relative to a $\Lambda$CDM reference simulation.}
    \label{fig:2D-slices-intro}
\end{figure}

Besides radiation and non-zero curvature, in this paper we allow for a DDE background component in the $D$-time integrators, for which we employ the Chevallier--Polarski--Linder (CPL) parameterisation~\cite{Chevallier:2000qy,Linder:2002et}, as also adopted in the recent DESI cosmological analyses \cite{DESI:2024mwx,DESI:2025zgx}; however, we note that higher-order DDE models (e.g.\ \cite{Taylor:2024whh,Nesseris:2025lke}) could also be incorporated if needed. While radiation leaves distinct signatures on rather large cosmic scales and at early times, DDE primarily affects the late-time evolution of the LSS; in this sense, radiation and DDE have largely complementary effects on structure formation. Furthermore, we do also allow for non-zero spatial curvature which, as is well known, can lead to partial degeneracies with DDE signatures in expansion and growth histories \cite{Clarkson:2007bc,Shafieloo:2011zv}. In summary, for robust cosmological inference, we deem it necessary to be equipped with a theoretical framework that is sufficiently versatile for exploring plausible extensions beyond $\Lambda$CDM as well as to identify potential degeneracies within the cosmological parameter space; see \autoref{fig:2D-slices-intro} for illustrations of the imprints on the LSS arising from the wide range of models explored in this work.

\begin{table}[t]
    \centering
    \renewcommand{\arraystretch}{1.2}
    \begin{tabular}{lcccccc}
        \hline\hline
        Code/method & Fast & Field level
                    & DDE & Curvature & Radiation & Big Bang ini \\
        \hline
        \textsc{Gadget-4}~\cite{2021MNRAS.506.2871S}
            & \xmark & \cmark & \xmark & \cmark & \xmark & \xmark \\
        \textsc{MP-Gadget}~\cite{Bird:2022ulj}
            & \xmark & \cmark & \cmark & \cmark & \cmark$^{*}$ & \xmark \\
        \textsc{Abacus}~\cite{Garrison:2021lfa}
            & \xmark & \cmark & \cmark & \cmark & \xmark & \xmark \\
        \textsc{PKDGRAV3}~\cite{Potter:2016ttn}
            & \xmark & \cmark & \cmark & \cmark & \cmark & \xmark \\
        \textsc{Concept}~\cite{Dakin:2021ivb}
            & \xmark & \cmark & \cmark & \cmark & \cmark$^{*}$ & \xmark \\
        \textsc{PySCo}~\cite{Breton:2024euo}
            & \xmark & \cmark & \cmark & \xmark & \cmark$^{*}$ & \xmark  \\
        \hline
        \textsc{BACCOemu}~\cite{Angulo:2020vky}
            & \cmark & \xmark & \cmark & \xmark & \xmark & N/A \\
        \textsc{DarkEmulator2}~\cite{tanaka2026darkquestiiwidecoverage} & \cmark & \xmark & \cmark & \cmark & \xmark & N/A \\
        \textsc{EuclidEmulator2}~\cite{Euclid:2020rfv}
            & \cmark & \xmark & \cmark & \xmark & \cmark$^{*}$ & N/A \\
        \textsc{CosmicEmu}~\cite{Heitmann:2015xma}
            & \cmark & \xmark & \cmark & \xmark & \xmark & N/A \\
        \hline
        \textsc{L-Picola}~\cite{Howlett:2015hfa}
            & \cmark & \cmark & \xmark & \cmark & \xmark & \xmark \\
        \textsc{MG-Picola}~\cite{Winther:2017jof}
            & \cmark & \cmark & \cmark & \xmark & \xmark & \xmark \\
        \textsc{FML-Cola}~\cite{Mauland:2023ses}
            & \cmark & \cmark & \cmark & \cmark & \cmark & \xmark \\
        \hline
        \textsc{FastPM} (this work)
            & \cmark & \cmark & \cmark & \cmark & \cmark & \cmark$^\dagger$ \\
        \textsc{BullFrog} (this work)
            & \cmark & \cmark & \cmark & \cmark & \cmark & \cmark \\
        \hline\hline
    \end{tabular}
\parbox{\textwidth}{    
\begingroup
\vspace{2mm}
\footnotesize
$^*$ Radiation included in the background evolution (e.g.\ through CLASS interface~\cite{Lesgourgues:2013bra}) but its density cannot be varied. \\[-0.075cm]
$^\dagger$ Big-Bang initialisation not recommended for \textsc{FastPM} due to its missing 2LPT contribution.
\endgroup
}
    \caption{Overview of selected cosmological simulation and
emulation methods, some of their key capabilities and support
for background-level extensions to $\Lambda$CDM. Fast methods denote here emulators (\textsc{BACCOemu}, \textsc{DarkEmulator2}, \textsc{EuclidEmulator2}, and \textsc{CosmicEmu}), or fast integration methods based either on the \textsc{COLA} framework (\textsc{L-Picola}, \textsc{MG-Picola}, and \textsc{FML-Cola}) or the $D$-time framework (\textsc{FastPM} and \textsc{BullFrog}). All listed simulations support  beyond-$\Lambda$CDM features as indicated and are also field-level capable, whereas we are only aware of respective beyond-$\Lambda$CDM emulators that provide power spectra outputs. All listed DDE-capable methods employ the CPL parametrisation. For \textsc{FastPM} and \textsc{BullFrog}, `this work' refers specifically to the inclusion of DDE, spatial
curvature and radiation, and the extension of Big Bang
initialisation (ini) to cosmologies with radiation. 
    }
    \label{tab:simulation_codes}
\end{table}

There are, of course, already simulation codes or methods available that go beyond vanilla $\Lambda$CDM at the background level; 
see \autoref{tab:simulation_codes} for an overview.
These are in particular several $N$-body codes \cite{2021MNRAS.506.2871S,Bird:2022ulj,Garrison:2021lfa,Potter:2016ttn,Dakin:2021ivb,Breton:2024euo} and emulators~\cite{Angulo:2020vky,Euclid:2020rfv,Heitmann:2015xma}. Standard simulations beyond $\Lambda$CDM provide field-level predictions which are computationally expensive, while corresponding emulators are extremely fast, but they are currently only available for power-spectrum estimation. Fast simulation techniques, such as those mentioned above or based on the \textsc{Cola} method~\cite{Howlett:2015hfa,Winther:2017jof,Mauland:2023ses}, thus occupy an attractive middle ground, combining computational efficiency with the ability to make predictions at the field level.

In principle, all simulation codes listed in \autoref{tab:simulation_codes} could support the considered $\Lambda$CDM extensions, with some of the required modifications being fairly modest. Flagship simulation codes such as \textsc{Gadget-4}~\cite{2021MNRAS.506.2871S}, \textsc{Abacus}~\cite{Garrison:2021lfa} or \textsc{PKDGRAV3}~\cite{Potter:2016ttn} are highly accurate and versatile. However, training emulators across expanded cosmological parameter spaces such as in $kr$DDE remains computationally demanding --- a challenge that can be mitigated by efficient simulation techniques such as those presented in this work.

Among the methods listed, only \textsc{BullFrog} supports Big Bang initialisation while maintaining the desired 2LPT accuracy to suppress perturbative truncation errors. This has been shown in ref.\,\cite{Rampf:2024uvj} for its $\Lambda$CDM variant, and is generalised in the present work to the $kr$DDE model. In principle, \textsc{FastPM} could also be initialised at the Big Bang; however, due to the missing 2LPT contribution, the particle displacements during the first time step would have to remain sufficiently small in order to suppress perturbative truncation errors. Such small displacements at early times, in turn, can give rise to discreteness-induced transients associated with the lattice structure of the numerical grid, which could be suppressed, but would require additional numerical measures~\cite{2016MNRAS.461.4125G,Michaux:2020yis}.

Being able to start simulations (and growing-mode LPT) directly at the Big Bang has at least two advantages: (1) an external initial condition generator is not required, thereby simplifying the numerical implementation; and (2) it effectively implements a so-called backscaling approach~\cite{Fidler:2017ebh} where the multi-fluid dynamics in the context of general relativity are reduced to a simple initial condition prescribed at the Big Bang. Our approach thus extends the advantages of Big-Bang initialisation and 2LPT accuracy to a broader class of cosmologies, while retaining the computational efficiency of the \BF\ framework. Importantly, being able to accommodate radiation in both $N$-body integration and LPT is also a prerequisite for consistently incorporating massive neutrinos, given their transition from relativistic to non-relativistic behaviour during cosmic evolution. This extension is pursued in the accompanying paper~\cite{BFmassivenu2026}.

This paper is organised as follows. In \autoref{sec:BF} we provide a nutshell section explaining the ideas of the \textsc{BullFrog} construction and summarising the necessary steps to generalise it to the considered $kr$DDE model. In \autoref{sec:model-imp} we detail the underlying assumptions and numerical implementation. Numerical structure growth tests and results at the level of the power spectrum are discussed and validated in \autoref{sec:numerics}. We conclude in \autoref{sec:conclusions}.
Further mathematical derivations are provided in the appendices. In particular, starting from the full fluid system, we derive the peculiar fluid equations in $kr$DDE in app.~\ref{app:fluid-deriv}. Asymptotic considerations required for accurate initialisation at the Big Bang are provided in app.~\ref{app:Lin-Asy}, while app.~\ref{app:LPT} presents LPT solutions in $kr$DDE cosmologies. \\[-0.3cm]

\newpage

\noindent {\it Notation and nomenclature:} We denote comoving Eulerian and Lagrangian coordinates with $\fett x = \fett r/a$ and $\fett q$ respectively, with $\fett r$ being the physical coordinate and~$a$ the cosmic scale factor, normalised to unity at the present time. For the considered $kr$DDE cosmology, we employ the linear growth $D$ as a time variable and normalise it in a non-standard fashion with $D(a)|_{a=0} = 2\fr/3$ and $\partial_a D(a)|_{a=0} =1$, where $f_{\rm r0} =\Omega_{\rm r0}/\Omega_{\rm m0}$ denotes the present-day ratio of radiation to matter density. When discussing the leapfrog scheme for $D$-time integrators, we suppress the explicit dependence on~$\fett q$ or similarly on $N$-body particle indices for notational simplicity. We consider temporal advancements for $D : D_n \to D_{n+1}$ with potentially non-uniform increment $\Delta D = D_{n+1}-D_n$ from step $n \to n+1$. Temporal evaluations of a given function~$E(D)$ w.r.t.\ step~$n$ are abbreviated with $E_n := E(D)|_{D =D_n}$. We call an integrator ``$p$LPT consistent'' if its particle trajectories and velocity agree with the respective LPT predictions up to order $p=1,2$, after each completed time step and before shell-crossing.

\section{\BF\ beyond \texorpdfstring{$\fett \Lambda$}{L}CDM in a nutshell}
\label{sec:BF}

\BF\ was recently introduced assuming a standard $\Lambda$CDM cosmology \cite{Rampf:2024uvj}. Here we motivate its construction directly from the governing equations and demonstrate that modifications to the background cosmology can be incorporated straightforwardly, with details provided in \mbox{apps.~\ref{app:fluid-deriv}--\ref{app:LPT}.} 
In essence, changing the background cosmology affects only the solutions of the ODEs for the linear and second-order growth functions of the displacement field, $D(t)$ and $E(t)$, but not the fundamental form of the 2LPT solution. 
Since these growth functions constitute the only cosmological input to \BF, the structure of the integrator remains invariant. However, selecting growing mode-solutions for these ODEs requires special care when setting its initial conditions, especially in the presence of nonzero radiation, as otherwise long-lived transients are excited.

Numerical ($N$-body) simulations for cosmic structures aim to solve
\be \label{eqs:EoM-start}
   \fett x' = \fett u \,, \qquad 
   \fett u' = - a^2 \nabx \Phi_N \,, \qquad 
   \nabla_x^2 \Phi_N = \frac{3}{2} \frac{H_0^2 \Omega_{\rm m0}}{a} \delta_N \,,
\ee
where a prime denotes a total time derivative w.r.t.\ superconformal time, defined with $\dd \tau = a^{-2} \dd t$, while $\delta_N$ is the matter density contrast determined from the particle positions~$\fett x=\fett x(\fett q,t)$. Standard time integrators require incremental step sizes to achieve accurate solutions for eqs.~\eqref{eqs:EoM-start}, leading to significant computational cost. Fast simulation approaches such as \fastpm\ and \BF\ instead incorporate analytical insights directly into the time integrator, enabling accurate predictions on mildly nonlinear scales already with a few mega time steps. For both of these integrators, a suitable choice of temporal coordinate is important, which we motivate below by considering linearised dynamics.

Formally linearising eqs.~\eqref{eqs:EoM-start} about its steady state, one arrives at the well-known ordinary differential equation for the linear growth~$D(t)$ of density fluctuations 
\be \label{eq:ODE-D}
  D''  - \frac{3}{2} H_0^2 \Omega_{\rm m0} a D = 0 \,,
\ee
which, as is well known, accurately captures structure growth on very large cosmic scales. 
Crucially, the ODE~\eqref{eq:ODE-D} is invariant to changes to the background cosmology, as the latter only enters through the Friedmann equations; specifically, the ODE is valid for the $kr$DDE cosmology considered in this work. Guided by this observation, we use the linear growth $D$ as time variable and rewrite eqs.~\eqref{eqs:EoM-start} accordingly. Using $\dd D = D'\dd \tau$ and introducing the rescaled velocity $\fett v=\fett u/D'$, one finds
\begin{align} 
  \label{eqs:EoM-inter}
  &{ \frac{\dd}{\dd D}\fett x = \fett v \,, \qquad 
   \qquad %
   \frac{\dd}{\dd D} \fett v = \mathcal{A}(t) \,\fett v - \mathcal{B}(t)\, \nabx \Phi_N } \,.
\intertext{Here, $\mathcal{A}$ and $\mathcal{B}$ are time-dependent functions whose explicit form will not be needed below. To implement the formulation~\eqref{eqs:EoM-inter} numerically, its time derivatives are discretised (while spatial derivatives are treated separately).
For a linear time-stepping $D_n\to D_{n+1}$ with increment $\Delta D>0$, a generic discretisation reads}
\label{eqs:EoM-discrete}
 &{ \frac{\fett x_{n+1}-\fett x_n}{\Delta D} = \fett v_n \,, \qquad
 \frac{\fett v_{n+1} - \fett v_n }{\Delta D} = 
 \mathcal{A}(t) \fett v_n - \mathcal{B}(t) D^{-1}_{\fett{\cdot\cdot}}\nabx \varphi_N(\cdot\cdot) \,, }
\intertext{%
where $\varphi_N = 2a \Phi_N/(3H_0^2 \Omega_{\rm m0})$  implying a Poisson equation $\nabla_x^2 \varphi_N = \delta_N$ that is autonomous in time, and we included  the ellipsis ``$\cdot\cdot$'' as the specific time of evaluation depends on details of the employed scheme. Within a discretised setup, the algebraic structure of the equations is altered, which should be also reflected by appropriate choices for the appearing $\mathcal{A}, \mathcal{B}$ coefficients. Moreover, to ensure quadratic convergence towards the exact solution --- assuming sufficient smoothness of $\varphi_N$ --- it is convenient to embed the discretised system within a second-order leapfrog scheme, such as the drift-kick-drift (DKD) formulation~\cite{List:2023jxz}
}
&\boxed{\begin{aligned}
    \fett{x}_{n+1/2} &= \fett{x}_n +\frac{\Delta D}{2}\fett{v}_n \,,  \\
    \fett{v}_{n+1} &= \alpha_n \fett{v}_n - \beta_n D^{-1}_{n+1/2}\nabx \varphi_N(\fett{x}_{n+1/2}) \,,  \\
    \fett{x}_{n+1} &= \fett{x}_{n+1/2} + \frac{\Delta D}{2}\fett{v}_{n+1} \,.
\end{aligned}} \label{eqs:DKD}
\intertext{%
Equations~\eqref{eqs:DKD} comprise the DKD variant of so-called $D$-time (or $\mathit\Pi$) integrators \cite{List:2023jxz, Rampf:2024uvj}, on which we focus in this work, although our considerations directly carry over to the kick-drift-kick (KDK) variant.
For specific choices of $\alpha_n$ and $\beta_n$, the scheme~\eqref{eqs:DKD} reproduces known fast integrators such as \fastpm~\cite{2016MNRAS.463.2273F} --- which is second-order accurate, 1LPT consistent and symplectic.
In the present work, we instead adopt the \BF\ weights \cite{Rampf:2024uvj}}
   &\boxed{ \alpha_n= \frac{\pD E_{n+1}-F_{n+1/2}}{\pD E_n - F_{n+1/2}} 
   \stackrel{\rm EdS}{\asymp} \frac{4 \mathfrak{n}( 4\mathfrak{n} + 1 ) -5}{4 \mathfrak{n} (4\mathfrak{n} +7) +7} \,,  \qquad
    \beta_n = 1-\alpha_n\,, } \label{eqs:BF-weights}
\end{align}
which imply second-order accuracy paired with 2LPT consistency, where EdS refers to an Einstein--de Sitter universe. The second-order growth function in LPT satisfies the ODE
\be \label{eq:ODE-E}
   E'' - \frac{3}{2} H_0^2 \Omega_{\rm m0} a (E-D^2) = 0 \,,
\ee  
and $F_{n+1/2} = D_{n+1/2}^{-1} [E_n + \Delta D \pD E_n/2] -D_{n+1/2}$, while $\mathfrak{n} = a_n/\Delta a$ (equal to $n$ for uniform time stepping starting from $a_0 = 0$). Like its counterpart~\eqref{eq:ODE-D}, the ODE~\eqref{eq:ODE-E} for the second-order growth remains valid for the considered $kr$DDE cosmology. See app.~\ref{app:fluid-deriv} for derivations starting from the total fluid equations in physical coordinates.

The temporal weights~\eqref{eqs:BF-weights} are adjusted such that the updated position and velocity, $\fett x_{n+1}$ and $\fett v_{n+1}$, reproduce the corresponding 2LPT solutions (see app.~\ref{app:LPT})
\be \label{eqs:2LPT}
  \fett x^{\rm 2LPT} = \fett q - D \nabq \varphi^{\rm ini} + E \nabq \Phi^{(2)} \,, \qquad 
  \fett v^{\rm 2LPT} =  - \nabq \varphi^{\rm ini} + \pD E \nabq \Phi^{(2)} \,,
\ee
to second order and before shell-crossing, and when evaluated at $D=D_{n+1}$.
Here, 
\be \label{eq:backscaling}
  \varphi^{\rm ini} = D^{-1}(a_{\rm today}) \nabla^{-2}\delta_{\rm lin}(a_{\rm today})
\ee
is the gravitational potential scaled back from $a=a_{\rm today}$, and
$\nabla_{\fett q}^2 \Phi^{(2)}= (1/2)[ \varphi_{,ll}^{\rm ini} \varphi_{,mm}^{\rm ini} - \varphi_{,lm}^{\rm ini} \varphi_{,lm}^{\rm ini}]$, assuming Einstein summation (see e.g.\ ref.\,\cite{Michaux:2020yis} on how to obtain a realisation for $\varphi^{\rm ini}$ based on linear Einstein--Boltzmann solvers).

\begin{figure}[t]
    \centering
    \includegraphics[width=0.7\linewidth]{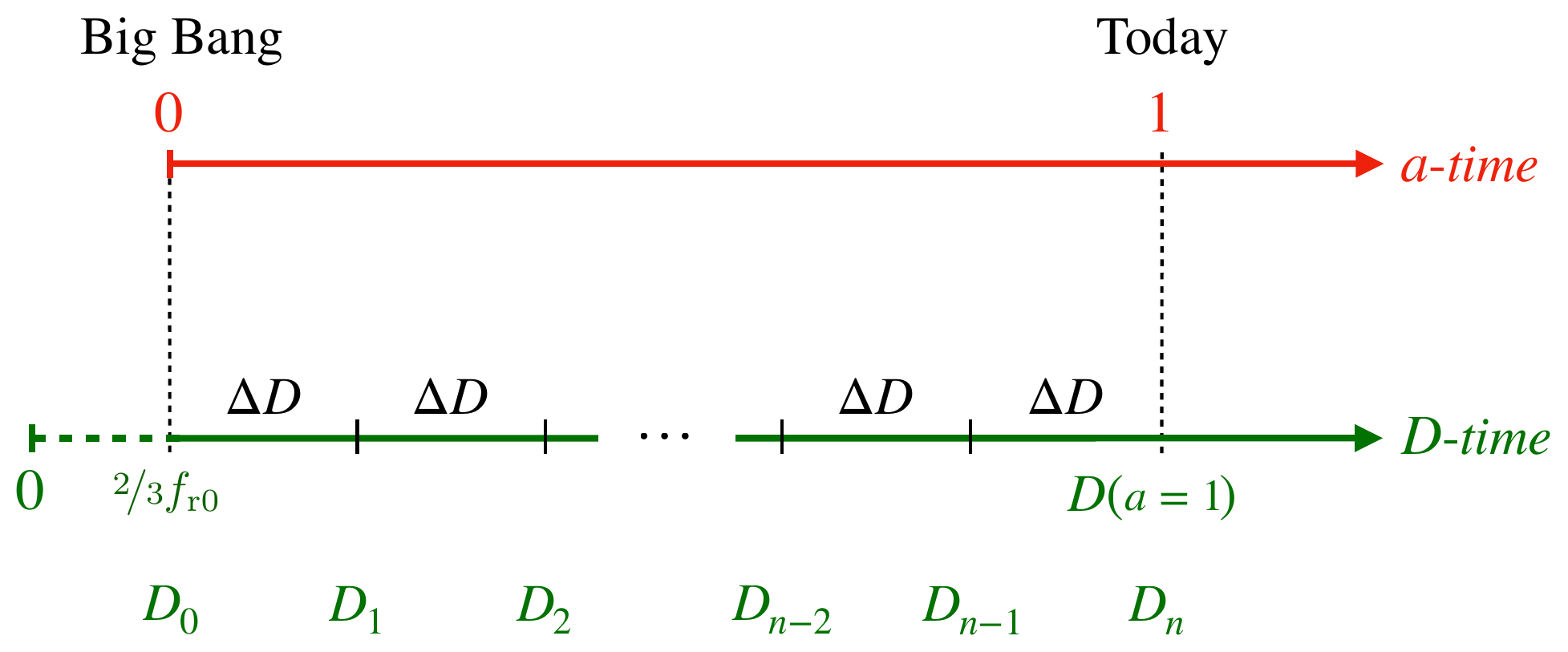}
    \caption{Sketch of the time axes in the presence of radiation. The radiation-induced offset is exaggerated for visual clarity, and for simplicity we here assume uniform spacing~$\Delta D =(D_n -D_0)/n$ for $n$ time steps.}
    \label{fig:time-lines}
\end{figure}

Importantly, since the 2LPT solution~\eqref{eqs:2LPT} is invariant under modifications of the background cosmology, the same is true for the derived \BF\ weights~\eqref{eqs:BF-weights} (analogously for \fastpm, as well as for both KDK variants). The only remaining --- but crucial --- ingredient with growing-mode initial conditions is to provide appropriate initial data for the ODEs~\eqref{eq:ODE-D} and~\eqref{eq:ODE-E}, which we find to be 
\be \label{eqs:ICsODE-nut}
 D=D_{\rm ini}(a) := \frac 2 3 f_{\rm r0} + a \,, \quad \,\,
 E=E_{\rm ini}(a) := \begin{cases} 
                        -(3/7) a^2 \,, & \fr =0 \\
                        - (2/3)f_{\rm r0}a -(1/2)a^2 \,, & \fr \neq 0 \
                    \end{cases} \,,
\ee
specified at $a= a_{\rm ini} \ll f_{\rm r0} =\Omega_{\rm r0}/\Omega_{\rm m0}$. We note that the two branches of $E_{\rm ini}$ do not need to coincide as $\fr\to0$, reflecting the singular nature of the limit and the non-uniformity of the asymptotic expansion about $a=0$. This choice of initial data, derived from novel asymptotic consistency relations in app.~\ref{app:Lin-Asy}, ensures that the underlying fluid description remains regular as $a \to 0^+$, even in the presence of radiation, thereby enabling \textsc{BullFrog} (and LPT) in $kr$DDE to be initialised directly at the Big Bang. The corresponding Big-Bang initial conditions for \BF\ at $D=D_0 = (2/3)\fr$ are $\fett x_0 = \fett q - D_0 \nabq \varphi^{\rm ini}$ and $\fett v_0 = - \nabq \varphi^{\rm ini} + \pD E_0 \nabq \Phi^{(2)}$, which notably requires the computation of the 2LPT spatial field~$\Phi^{(2)}$ in the presence of radiation ($\fr\neq0$) --- another nontrivial consequence of our analysis. See \autoref{fig:time-lines} for an illustration of the accompanied time lines with the initial data.

In the following section, we provide details on the used assumptions, and how the integrator is numerically implemented; readers not interested in the details may go directly to the results \autoref{sec:numerics}.

\section{Model assumptions and numerical implementation}\label{sec:model-imp}

For the cosmological background, we consider the general Friedmann equation
\begin{align}
    \left( \frac{H}{H_0} \right)^2 = \Omega_{\rm{r0}} a^{-4} + \Omega_{\rm{m0}} a^{-3}  + \Omega_{\rm{k0}} a^{-2} + \Omega_{\DE }(a) \,, \label{eq:fried}
\end{align}
where $H=\dot a/a$ and $\Omega_{\rm m0} = \Omega_{\rm b0}+ \Omega_{\rm c0}$. We assume a DE equation-of-state parameter according to the CPL parametrisation $w_\DE = w_0 + w_a(1-a)$~\cite{Chevallier:2000qy,Linder:2002et}, implying
\be
 \Omega_{\DE }(a) = \Omega_{\DE 0} \,a^{-3(1+w_0+w_a)} {\rm e}^{3w_a(a-1)} \,.
\ee
The last expression is derived from integrating the DE continuity equation  $\partial_a \Omega_{\DE } = - 3 \Omega_{\DE } (1 + w_\DE )/a$ from $a$ to $a(t_{\rm today}) = 1$.
We stress that \BF\ is not limited to the above (specific DE) background model; for example, complementary (higher-order CPL) parametrisations as suggested by refs.~\cite{Taylor:2024whh,Nesseris:2025lke} are amenable as well.

To solve numerically for $D$ and~$E$ --- the sole theoretical input of \BF\ --- we transform the ODEs~\eqref{eq:ODE-D} and~\eqref{eq:ODE-E} from superconformal time $\tau$ to scale-factor time $a$, using $\dd a = a^2 \dot a \dd \tau$ while substituting $\dot a$ via the Friedmann equation~\eqref{eq:fried}. In the present work, we adopt backscaled initial conditions~\eqref{eq:backscaling}, which require that \BF\ be initialised in the growing mode (see e.g.\ \cite{Michaux:2020yis}). 
For the model considered here, this is achieved by imposing the conditions~\eqref{eqs:ICsODE-nut} at $a = a_{\rm ini}$ when specifying the initial data for the ODE system. We emphasise that the constant term in $D_{\rm ini}$ involving $f_{\rm r0} =\Omega_{\rm r0}/\Omega_{\rm m0}$ must be included even if the radiation content is tiny, together with the necessary condition that $a_{\rm ini} \ll f_{\rm r0}$, which ensures that
transients are sufficiently suppressed (see below).

Regarding normalisation conventions, our \BF~implementation sets $a(t_{\rm today})=1$, but takes the normalisation of $D$ (and $E$) as implied by the initial conditions~\eqref{eqs:ICsODE-nut}. For example, for a cosmology with constant dark energy $f_{\DE0}=\Omega_{\Lambda0}/\Omega_{\rm m0}$, radiation content $f_{\rm r0}$, and spatial curvature $f_{\rm k0}=\Omega_{\rm k0}/\Omega_{\rm m0}$, the corresponding early-time growing mode reads (see app.~\ref{app:ini} for derivations)
\be \label{eq:early-grow-krLCDM}
  D(a) =  \sum_{n=0}^\infty c_n a^n 
   = \frac 2 3 f_{\rm r0} + a 
     - \frac{2f_{\rm k0} }{9 f_{\rm r0}}a^3
     + \frac{f_{\rm k0}}{8 f_{\rm r0}^2} a^4
     + \mathcal O(a^5) \,, \qquad \quad |a| < a_\star \simeq f_{\rm r0} \,,
\ee
where $a_\star$ denotes the cosmology-dependent radius of convergence of the $a$-series expansion with coefficients~$c_n$; we note that $a_\star$ affects only the analytical representation of the initial data for initialising the numerical solution of~\eqref{eq:ODE-D}, but not the numerical solution of~$D$ which of course is valid for arbitrary late times. Also, if desired, \BF\ could employ the normalised growth $D/D(a_{\rm today})$ as a time variable, which however requires a manual reversion of that normalisation when computing the kick coefficients~\eqref{eqs:BF-weights}.

For the numerical implementation, we generate backscaled initial conditions~\eqref{eq:backscaling} using the linear Einstein--Boltzmann code \textsc{CLASS} \cite{Lesgourgues:2013bra}. By default, the initial data is passed over to the $N$-body module~\cite{List:2025fpw} of \textsc{Disco-DJ} \cite{hahn2023disco}, which implements \BF\ using a particle-mesh scheme, supporting single or double precision and the option for automatic differentiation on a single GPU. We have extended the ODE solver within \textsc{Disco-DJ}, which now outputs the growth functions and \BF\ weights~\eqref{eqs:BF-weights} for the background cosmology~\eqref{eq:fried}.\footnote{\url{https://github.com/cosmo-sims/DISCO-DJ}}
Furthermore, to overcome the memory limitations of a single GPU and to enable simulations with larger particle numbers, we have also implemented \BF\ beyond $\Lambda$CDM in \textsc{Gadget-4}~\cite{2021MNRAS.506.2871S},\footnote{\url{https://wwwmpa.mpa-garching.mpg.de/gadget/}} thereby employing the \textsc{TreePM} algorithm for accurate force computations on multiple CPUs. We use this implementation for the high-resolution tests presented in  \autoref{sec:high-res}. Regarding the temporal step-size, for simplicity we adopt a simple linear-in-$D$ spacing after the initial step, which by default extends from $z : \infty \to 49$.

Unless stated differently, all simulations are performed in a box of length $1\,\mathrm{Gpc}/h$, employing $512^3$ particles and a force mesh with resolution $1024^3$. The particle Nyquist frequency is $k_{\rm Ny} = \pi N^{\nicefrac{1}{3}} L^{-1} \simeq  1.6\,h/$Mpc. 
In the \textsc{Disco-DJ} implementation, we mitigate spatial discreteness effects through Fourier sheet interpolation \cite{Hahn2016PhaseSpace,2020MNRAS.495.4943S,List:2023kbb} for the initial BF step.

\begin{table}[t]
\centering
\begin{tabular}{lcccccccccc}
\toprule
Model 
& $\Omega_{\rm c0}$ 
& $\Omega_{\rm b0}$ 
& $\Omega_{\rm k0}$ 
& $\Omega_{\DE0}$ 
& $\Omega_{\rm r0}$ 
& $h$ 
& $\sigma_8$ 
& $n_s$ 
& $w_0$ 
& $w_a$ \\
\midrule

$\Lambda$CDM 
& 0.260 & 0.049 & 0.000 & 0.6910 & 0.0000
& 0.677 & 0.811 & 0.968 & $-$1.000 & \phantom{$-$}0.000 \\

$r\Lambda$CDM   
& 0.260 & 0.049 & 0.000 & 0.6900 & 0.0010 
& 0.677 & 0.811 & 0.968 & $-$1.000 & \phantom{$-$}0.000 \\

$k\Lambda$CDM

& 0.260 & 0.049 & 0.010 & 0.6810 & 0.0000 
& 0.677 & 0.811 & 0.968 & $-$1.000 & \phantom{$-$}0.000 \\

DDE
& 0.260 & 0.049 & 0.000 & 0.6910 & 0.0000 
& 0.677 & 0.811 & 0.968 & $-$0.858 & $-$0.300 \\

$kr$DDE  
& 0.260 & 0.049 & 0.010 & 0.6809 & 0.0001 
& 0.677 & 0.811 & 0.968 & $-$0.858 & $-$0.680 \\

DESI
& 0.258 & 0.050 & 0.000 & 0.6920 & 0.0000 
& 0.683 & 0.823 & 0.965 & $-$0.858 & $-$0.680 \\

\bottomrule
\end{tabular}
\caption{Cosmological parameter settings used in this work.
The setting `$\Lambda$CDM' corresponds to the Planck best-fit parameters of ref.\,\cite{Planck:2018vyg}, and `DESI' to the DESI+CMB best-fit results of ref.\,\cite{DESI:2024hhd}.
}
\label{tab:models}
\end{table}

We employ six different cosmologies as listed in \autoref{tab:models}, with the effective parameter space encompassing $\{ \Omega_{\rm m0}, \Omega_{\rm k0}, \Omega_{\rm r0}, \Omega_{\DE0}, w_0, w_a\}$. To our knowledge, no reference simulation or emulator in the literature exactly matches this parameter setup (see \autoref{tab:simulation_codes}). To validate our \BF\ implementation in the reduced parameter space $\{ {\Omega_{\rm m0}, \Omega_{\DE0}, w_0, w_a}\}$ against the emulator \textsc{BACCOemu}~\cite{Angulo:2020vky}, we consider the configurations DDE and, for reference, $\Lambda$CDM (Planck best-fit \cite{Planck:2018vyg}).  The setting~$kr$DDE is the most general in this work and adopts a relatively large curvature parameter but rather a realistic radiation density. Finally, the radiation [curvature] content in the model $r\Lambda$CDM [$k\Lambda$CDM] is deliberately amplified in order to highlight subtleties  in the structure growth, as discussed in \autoref{sec:growth}.

\section{Numerical results} \label{sec:numerics}

Here we validate the \BF\ implementation and compare its predictions against existing results in the literature. We begin with basic tests in \autoref{sec:growth}, examining the temporal evolution of the structure growth functions and demonstrating convergence of the nonlinear matter power spectrum $P$ with increasing numbers of time steps. The latter is defined with
\be 
  \left\langle \tilde \delta (\fett k_1)  \tilde \delta (\fett k_2) \right\rangle = (2\pi)^3 \delta_{\rm D}(\fett k_1 + \fett k_2)  P(k_1) \,,
\ee
where $\delta_{\rm D}$ is the Dirac delta, $|\fett k| = k$, while $\tilde \delta$ denotes the Fourier transform of the density contrast $\delta = (\rho - \bar \rho)/\bar \rho$. In \autoref{sec:res-all-models}, we present \BF\ predictions for the nonlinear power spectrum across all parameter settings as listed in \autoref{tab:models}. Then, in \autoref{sec:high-res}, we compare \BF\ results with \textsc{BACCOemu} \cite{Angulo:2020vky} within the overlapping region of parameter space $\{ {\Omega_{\rm m0}, \Omega_{\DE0}, w_0, w_a}\}$.

\subsection{Structure growth tests}
\label{sec:growth}

\begin{figure}[t]
    \centering
    \includegraphics[width=1.0\linewidth]{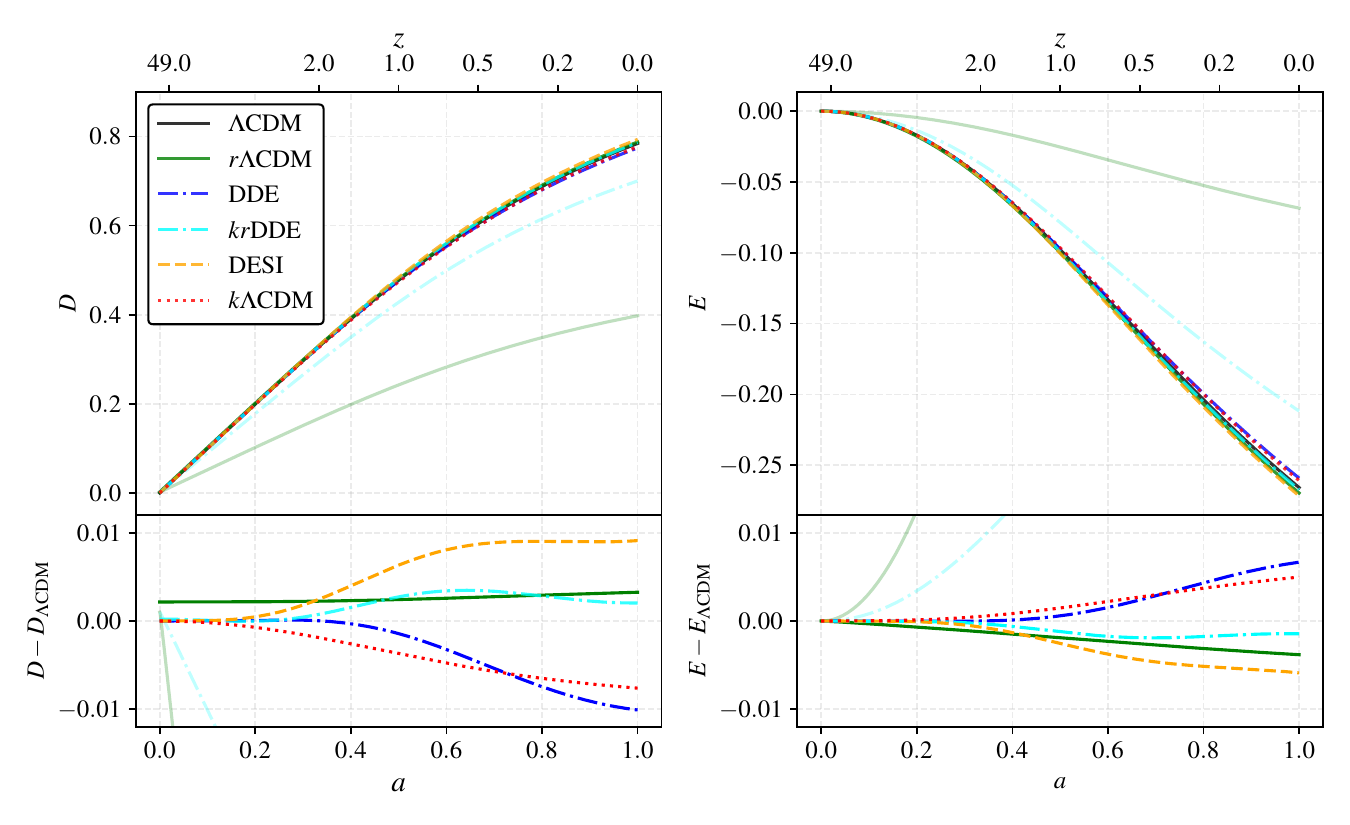}
    \caption{Linear growth $D$ (left panels) and second-order growth $E$ (right panels) as a function of $a$ for the considered models (\autoref{tab:models}). Solid lines denote results using the initial conditions~\eqref{eqs:ICsODE-nut} for the ODE system~\eqref{eq:ODE-D}, while faint lines result from spuriously neglecting the constant radiation term in the initial data.}
    \label{fig:DandEofa}
\end{figure}

Apart from initial data, the dependence on the cosmological background model of \BF\ is through the ODEs of the 1LPT and 2LPT growth functions, respectively given in eqs.~\eqref{eq:ODE-D} and~\eqref{eq:ODE-E}. In \autoref{fig:DandEofa} we show the temporal evolution of $D$ and $E$ for all considered parameter settings (\autoref{tab:models}). Solid lines denote solutions with growing-mode initial conditions~\eqref{eqs:ICsODE-nut} specified at $a_{\rm ini} = 10^{-6}$. In general, the deviations relative to the $\Lambda$CDM solution remain below one percent, even for the more extreme parameter settings considered. It is, however, worth noting that in this figure, only the temporal aspect of the cosmology dependence is shown, and the accumulated effects of changing the background is significantly larger when the cosmology-dependent initial data is nonlinearly evolved (see, e.g., \autoref{fig:res-all-models} further below).

For the cosmologies including radiation, $r\Lambda$CDM and $kr$DDE (see \autoref{tab:models}), we also show in \autoref{fig:DandEofa} results (with faint lines) when neglecting the constant mode~$\sim f_{\rm r0}$ in~\eqref{eqs:ICsODE-nut} upon initialising the ODE system (here specified at $a=a_{\rm ini} = 10^{-3}$ which is later than before, as otherwise the growth would stay close to zero at all times). Evidently, omitting this contribution leads to severely inaccurate solutions, an effect that we have verified to persist even for significantly smaller values of~$f_{\rm r0}$ and/or different initialisation times.

Next we discuss the accuracy of the position update in the \BF\ construction. Specifically, the kick weights of \BF\ are chosen such that the velocities $\fett v_{n+1}$ match {\it exactly} the 2LPT prediction~\eqref{eqs:2LPT} after each completed time step $n \to n+1$, to second order in perturbation theory and before shell-crossing, involving in particular the exact second-order growth~$\pD E_{n+1}$ for the velocity. In contrast, due to the discretised setup of the leapfrog integrator, the second-order growth of the updated positions involves a two-endpoint approximation, which, assuming exact 2LPT input at step~$n$, reads 
\be \label{eq:x_{n+1}}
   \fett x_{n+1} = \fett x_{n+\nicefrac{1}{2}} + \frac{\Delta D}{2}\fett{v}_{n+1}  = \fett q - D_{n+1} \nabq \varphi^{\rm ini} +  \left[  E_n + \frac{\Delta D}{2} \left( \pD E_n + \pD E_{n+1}\right) \right] \nabq \Phi^{(2)}\,, 
\ee
up to higher-order terms and assuming pre-shell-crossing dynamics; to arrive at the last equality we have plugged the \BF\ weights~\eqref{eqs:BF-weights} into eqs.~\eqref{eqs:DKD}. The square-bracketed terms thus approximate $E_{n+1}$, with a leading local error of $(\Delta D)^3 E_n'''/12$. Importantly, this error does not affect the claimed accuracy of the scheme, and is furthermore vanishingly small in matter domination. For nonzero radiation content, however, and ignoring the dynamical aspects of DDE, $E_n''' =1/(6 \fr) + \mathcal{O}(a(D_n))$ (see app~\ref{app:Easy}), and thus the $\Delta D^3$-residual is enhanced for small but nonvanishing $\fr$, which could affect the accuracy of the \BF\ solution at early times with large time steps. Note that this enhancement should not be extrapolated to the limit $\fr \to 0$ at fixed $a$, since the underlying early-time expansion is not uniform in $\fr$.

\begin{figure}[t]
    \centering
    \includegraphics[width=1.0\linewidth]{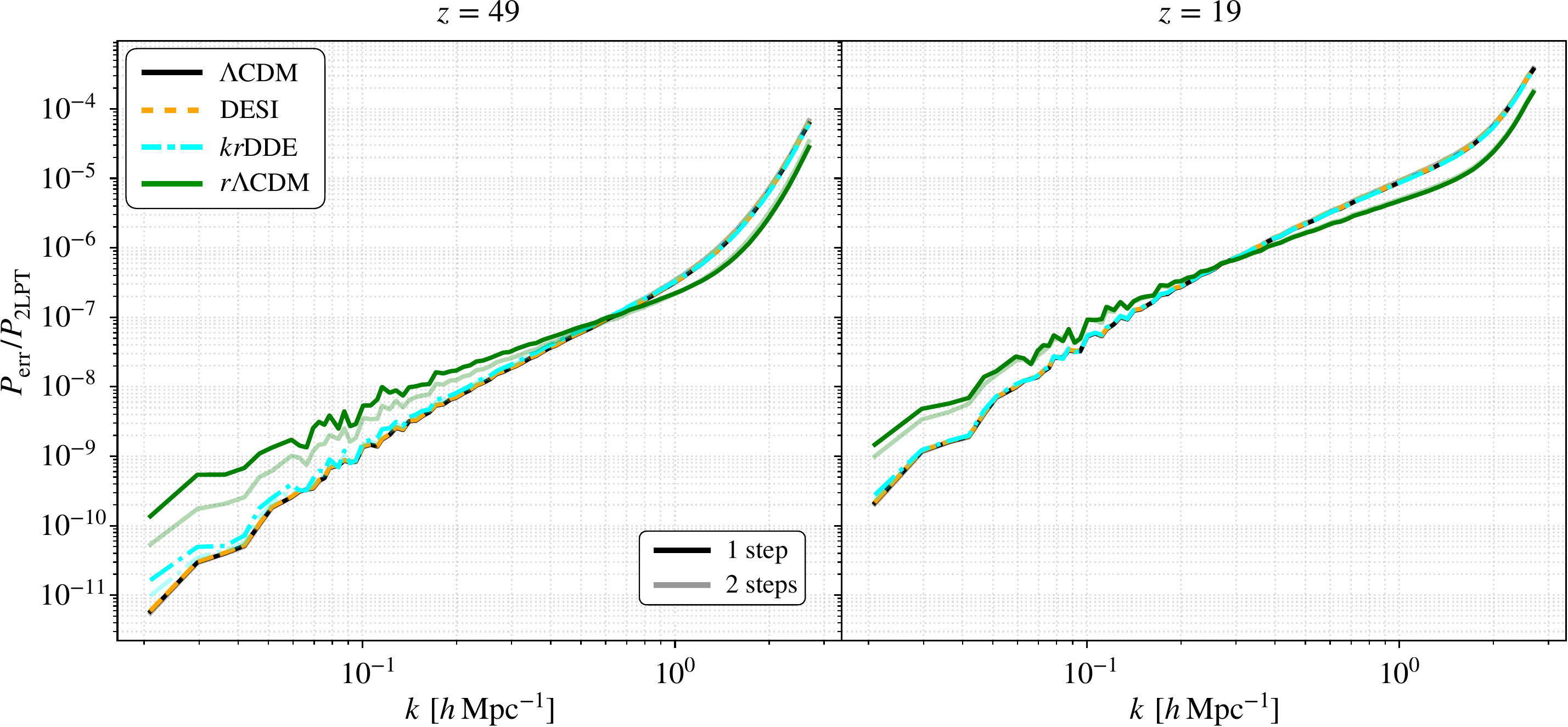}
    \caption{Relative error power spectrum $P_{\rm err}/P_{\twoLPT}$ of \BF\ solutions w.r.t.\ 2LPT at $z=49$ (left panel) and $z=19$ (right panel), for the cosmologies as listed in \autoref{tab:models}. Fully opaque and semi-transparent lines lines denote \BF\ solutions obtained with one and two time steps, respectively, in both cases starting directly at the Big Bang. For all considered cosmologies, the relative error decreases rapidly towards large spatial scales.}
    \label{fig:P_err}
\end{figure}

To quantify systematics related to potential enhancements triggered by the $\Delta D^3$-residual, we compare in \autoref{fig:P_err} \BF\ solutions against 2LPT when initialised directly at the Big Bang. Specifically, we show the error power spectrum $P_{\rm err} = \langle | \fett k \cdot [\tilde {\fett \psi}_{n\rm BF}- \tilde{\fett \psi}_{\twoLPT}]|^2\rangle_{|\fett k|=k}$  for a \BF\ solution with $n=1,2$ steps relative to the 2LPT power spectrum $P_{\twoLPT} = \langle | \fett k \cdot  \tilde{\fett \psi}_{\twoLPT}]|^2\rangle_{|\fett k|=k}$, employing all considered cosmologies as listed in \autoref{tab:models}; here, $\fett \psi = \fett x - \fett q$ is the displacement field. The left panel in \autoref{fig:P_err} shows the relative error power spectrum at $z=49$, a typical starting redshift for 2LPT-initialised simulations. Evidently, the relative error is well below $10^{-3}$ on all scales and tends to zero on large scales for all considered cosmologies, including those with nonzero radiation content. This indicates that the $\Delta D^3$ residual is not significantly enhanced for cosmologies with non-zero radiation content at such redshifts.
As expected, the error is largest on small spatial scales indicating that it is largely driven by 3LPT contributions already captured by a single \BF\ step (as argued in ref.~\cite{Rampf:2024uvj}, this is because \BF\ receives a force update while LPT does not). This statement is further supported by observing that the small-scale error increases when the redshift is reduced, as shown in the right panel for $z=19$ --- a typical redshift for initialising \BF\ or using 3LPT, but at which 2LPT becomes insufficient (see e.g.\ ref.~\cite{Michaux:2020yis}).

\begin{figure}[t]
    \centering
    \includegraphics[width=1.0\linewidth]{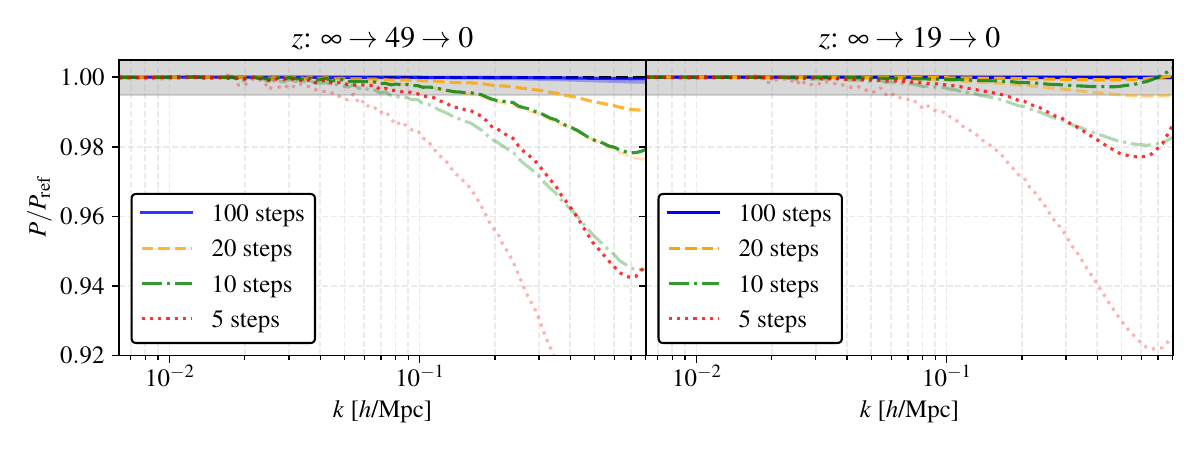}
    \caption{Convergence of the nonlinear matter power spectrum at $z=0$ with \BF, using the parameter settings $kr$DDE (\autoref{tab:models}). The reference solution is obtained with 200 \BF\ steps. Faint lines denote respective results for \fastpm. For the left [right] panel both integrators are initialised with a single \BF\ step until $z=49$ [$z=19$]. Here we use $256^3$ particles and we stop plotting at the Nyquist wavenumber.}
    \label{fig:P_growth}
\end{figure}

Finally, in \autoref{fig:P_growth} we investigate the convergence of \BF\ (solid lines) and \textsc{FastPM} (faint lines) at the level of $P(k)$ as a function of the number of time steps, using the $kr$DDE cosmology (\autoref{tab:models}) as an example. For computational ease, we use here $256^3$ particles implying $k_{\rm Ny} \simeq 0.8\,h/$Mpc. We show ratios of power spectra evaluated at $z=0$, where the reference solution is obtained with 200 \BF\ steps. For this convergence study, we fix the endpoint of the first \BF\ at $z=49$ in the left panel and at $z=19$ in the right panel, while subdividing the remaining steps uniformly in $D$ until $z=0$. \textsc{FastPM} is initialised with a 1 \BF\ step as well. A qualitative performance boost is observed for both \BF\ and \textsc{FastPM} if the first step is pushed to late redshifts, with both integrators reaching sub-percent level accuracy with 20 steps for the considered settings, as shown in the right panel. Similarly, \BF\ with 10 steps is accurate to about 2\% for early initialisation (left panel), while for late initialisation the corresponding solution is accurate to better than 0.25\%, down to the Nyquist scale (right panel). \textsc{FastPM}, in contrast, performs also well, but requires a few additional steps to reach the same accuracy up to a given spatial scale. This slightly slower convergence rate matches the observations made in the case of $\Lambda$CDM, and thus we deduce that the qualitative performance advantage of \BF \ over \textsc{FastPM} on the considered scales also persists for the $kr$DDE model. Nevertheless, we remark that the symplecticity of \textsc{FastPM} could become advantageous when resolving virialised systems at nonlinear spatial scales.

\subsection[\textsc{BullFrog} across the $kr$DDE parameter space]{\textsc{BullFrog} across the $\fett{kr}$DDE parameter space} \label{sec:res-all-models}

\begin{figure}[t]
    \centering
    \includegraphics[width=0.7\linewidth]{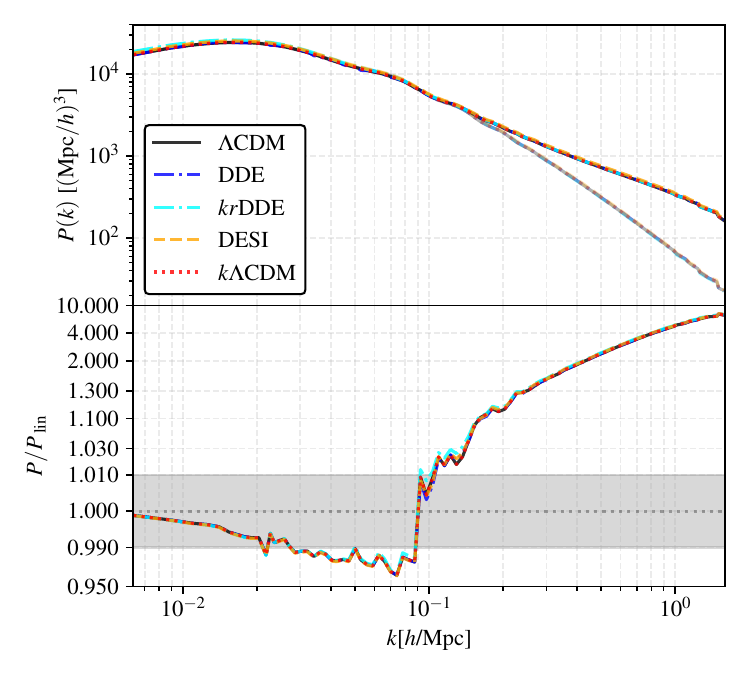}
    \caption{\BF\ results across the considered parameter space as detailed in \autoref{tab:models}. Results shown with solid lines are obtained with 200 \BF\ steps, while faint lines correspond to the respective realised linear power spectra, and we stop plotting at the particle Nyquist frequency. Note that the vertical axis of the lower ratio panel employs a nonlinear inverse hyperbolic sine scaling, $y \mapsto {\rm arcsinh}[1000(y-1)]$, in order to better resolve small deviations from unity while retaining the ability to display larger deviations. Note that the `DESI' cosmology has a $\sigma_8$ discrepant from the others.}
    \label{fig:res-all-models}
\end{figure}

In \autoref{fig:res-all-models} we present \BF\ results across a wide range of cosmologies (\autoref{tab:models}). Solid line styles refer to predictions with 200 \BF\ steps while results shown with faint lines corresponding to their realised linear power spectrum. Note that in this case we take the average of 2 power spectra, whose white noise fields have been inverted in order to reduce the effect of nonlinear couplings (see ref.~\cite{Angulo:2016hjd}), that introduce deviations between the linear power spectrum and its nonlinear correspondent, as was previously discussed in \cite{Takahashi_2008}. For the panel showing the ratios, we remark that the main differences appear between the linear power spectrum and the nonlinear one and this difference is not strongly dependent on cosmology. We note however that the only cosmology containing a radiation contribution shows slightly larger deviations compared to the ones without such a contribution. 

We have also validated that \BF\ in  $kr$DDE comes with essentially the same performance with (very) low number of time steps --- as reported for the $\Lambda$CDM case \cite{Rampf:2024uvj}. Indeed, across the considered cosmologies, the corresponding power spectra closely follow the higher-step predictions over a broad range of scales (not shown in \autoref{fig:res-all-models}), suggesting that low-step configurations may already provide sufficiently accurate forward models for certain cosmological applications. Given their low computational cost, they could be particularly attractive for inference methods requiring large numbers of simulation realisations. However, we caution that establishing the suitability of low-step \BF\ for precision cosmological inference, especially on the field level, requires further investigation that is beyond the scope of the present work.

\subsection{High-resolution tests}
\label{sec:high-res}

Finally, we compare the \BF\ performance against established results, for which we use, \textsc{BACCOemu}, the power spectrum emulator obtained from the \textsc{BACCO} simulation project~\cite{Angulo:2020vky,Arico:2023ocu}. This emulator was trained on high-resolution $N$-body simulations with a box length of~$1440\,{\rm Mpc}/h$ using~$4320^3$ particles. The covered parameter space of \textsc{BACCOemu} is $\{ {\Omega_{\rm m0}, \Omega_{\DE0}, w_0, w_a, m_\nu}\}$, where $m_\nu$ stands for massive neutrinos that we do not consider here (but see ref.~\cite{BFmassivenu2026}), and claims an overall precision of $2-3\%$ on $P(k)$ in the range $0.01<k/[h\,{\rm Mpc}^{-1}]<5$.

To approach the resolution of this reference setup, we have implemented \BF\ beyond $\Lambda$CDM in \textsc{Gadget-4}, 
leveraging its accurate and parallelised \textsc{TreePM} force solver. For these tests, we disabled the multi-stepping scheme in \textsc{Gadget-4} and use the same $D$-time stepping as in \textsc{Disco-DJ}. For the present experiment, we employ $1024^3$ particles with subsequent smaller box lengths $(1000, 500)\,{\rm Mpc}/h$, to validate spatial convergence. We chose a gravitational softening length of $9.765 \,{\rm kpc}/h$ for the regular lines and half of that for the faint line of the $500\,{\rm Mpc}/h$ box in order to have a comparison, where the mean inter particle separation is maintained for both box sizes.  The standard choice of softening length for a $500\,{\rm Mpc}/h$ box is $9.765\,{\rm kpc}/h$, calculated using $\varepsilon_{\rm soft}=XL_{\rm box}/N_{\rm part}$ with $X=1/50$; however, as was already argued in ref.\,\cite{Zhang_2019}, reducing $X$ for a given configuration can improve spatial resolution and numerical convergence.

Since discreteness suppression techniques (of the types as discussed in~\cite{List:2023kbb}) are not available in \textsc{Gadget-4},
we initialise \BF\ at $z=49$ using 2LPT initial conditions based on the $kr$DDE solutions derived in app.~\ref{app:LPT} together with the initial data~\eqref{eqs:ICsODE-nut} for the growth functions.
Furthermore, to suppress cosmic variance, each \BF\ prediction is obtained by using the above mentioned paired-simulation approach of ref.~\cite{Angulo:2016hjd}.

\begin{figure}[t]
    \centering
    \includegraphics[width=0.99\linewidth]{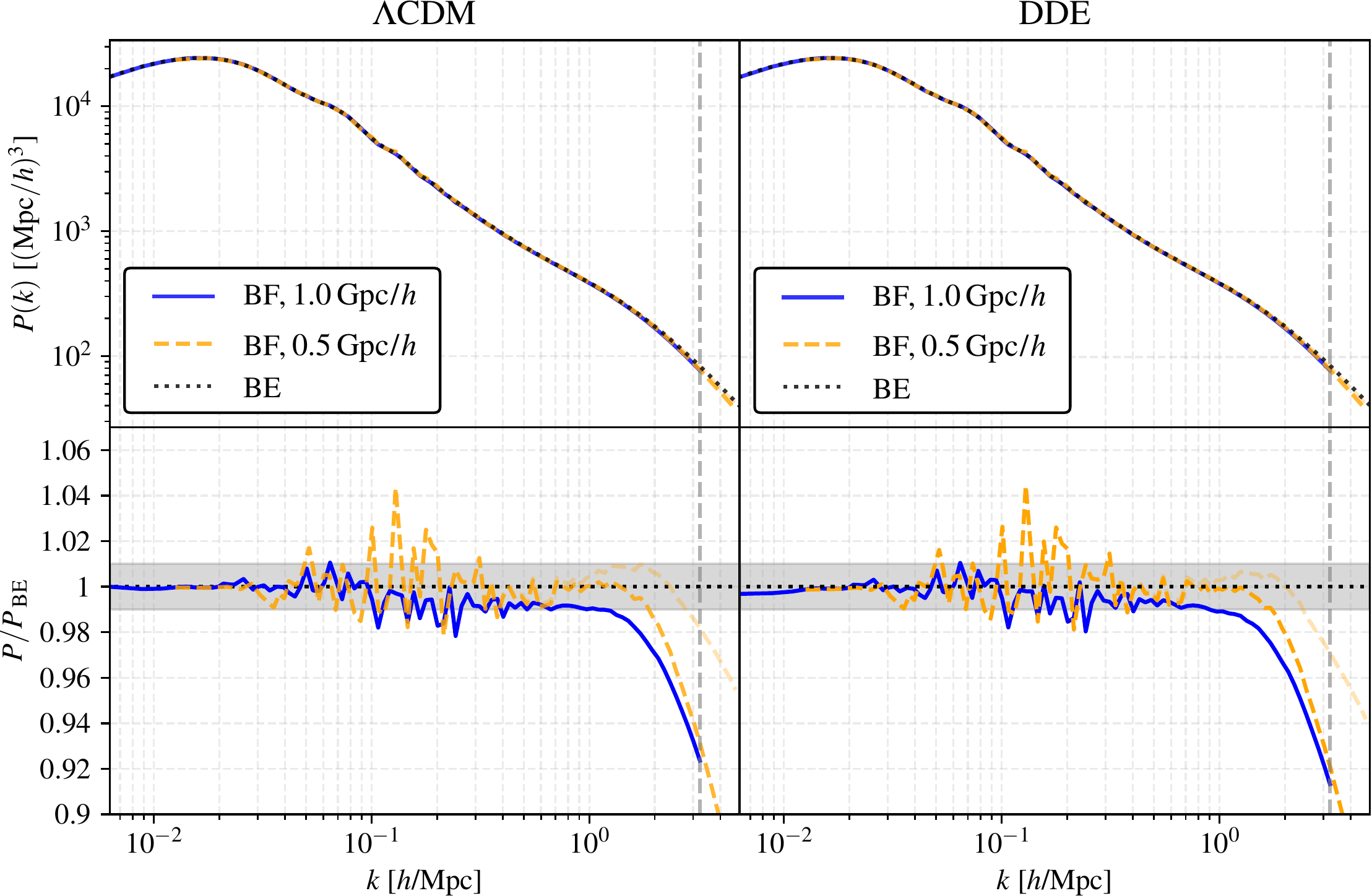}
    \caption{Nonlinear matter power spectrum at $z=0$ computed with \BF\ using 256 time steps, compared to \textsc{BACCOemu} (BE), for both the $\Lambda$CDM and DDE models (see \autoref{tab:models}). The grey vertical line shows the Nyquist wavenumber of the $1\,{\rm Gpc}/h$ box, while we stop plotting at the largest $k$ bin that \textsc{BACCOemu} can evaluate. Results shown in faint lines are obtained from a paired simulation with half of our base softening length, i.e., $4.883\,{\rm kpc}/h$ instead of $9.765\,{\rm kpc}/h$.}
    \label{fig:High_res_bacco_comparison}
\end{figure}

In \autoref{fig:High_res_bacco_comparison} we show the results, focusing on the $\Lambda$CDM (left panels) and the DDE setup (right panels); see \autoref{tab:models} for the respective parameter settings. All \BF\ results were obtained using 256 time steps, which likely could be reduced employing a late-time initialisation using 3LPT. Results in solid [faint] line style have been obtained using a gravitational softening of $9.765$ [$4.883$]$\,{\rm kpc}/h$.
Overall, the agreement between \BF~and \textsc{BACCOemu} is good especially on large scales, while there is an increasing discrepancy apparent at rather small scales. The latter is mostly due to the fact that the \BF\ simulations here use `only' $1024^3$ particles, while \textsc{BACCOemu} has been trained on simulations with $4320^3$ particles. Indeed, by decreasing the box size [while also adjusting the gravitational softening], the small-scale match can be improved as expected.

\section{Conclusions}\label{sec:conclusions}

We have shown that the recently introduced \BF\ time integrator~\cite{Rampf:2024uvj} for cosmological simulations can straightforwardly accommodate beyond-$\Lambda$CDM background modifications. Specifically, we have focused on the effects induced through dynamical dark energy (DDE) employing the CPL parametrisation~\cite{Chevallier:2000qy,Linder:2002et}, spatial curvature~($k$) and radiation~($r$). One motivation of allowing generic parameter settings in the $kr$DDE model is the recent but not yet confirmed findings of the DESI collaboration that dark energy could be time evolving~\cite{DESI:2024mwx,DESI:2025zgx}. In this respect, we deem it relevant to also include the effects of (small) curvature, since it could have a similar impact on expansion and growth histories than DDE (see e.g.~\cite{Clarkson:2007bc,Shafieloo:2011zv}). Direct geometrical effects of spatial curvature could in principle be incorporated as well, but are expected to be small for the matter dynamics on the scales considered here, while potentially becoming relevant for light-cone observables~\cite{Adamek:2025ylh}.

We also allow for the inclusion of radiation at the background level, which is a well-justified addition given that our Universe started with a radiation-dominated era.
From a relativistic perspective, retaining radiation in the background evolution is also a requirement of the backscaling prescription for Newtonian simulations to be in accordance with weak-field general relativity \cite{Fidler:2017ebh, Fidler:2017pnb}. With radiation included in the background evolution of \BF, the resulting Newtonian simulation can be embedded in a relativistic spacetime in a tailor-made {\it Newtonian motion} gauge, where the metric perturbations passively account for the effects of linear radiation perturbations on the nonlinear matter evolution. We will explore this relativistic interpretation of \BF\ in forthcoming work~\cite{BFmassivenu2026}.

All considered modifications can be straightforwardly accommodated in \BF; this is so since its sole construction relies on the first and second-order temporal growths of LPT, denoted $D(t)$ and $E(t)$, respectively. In essence, since the underlying ODEs for the growth functions are invariant under the background modifications~(eqs.~\ref{eq:ODE-D} and~\ref{eq:ODE-E}), so are the temporal weights~[$\alpha_n(t), \beta_n(t)$] of \BF\ that depend only on them (eqs.~\ref{eqs:BF-weights}). Furthermore, \BF\ with beyond-$\Lambda$CDM effects is a second-order accurate integrator (assuming as usual sufficiently smooth forces) and hence converges towards the exact solution for increasingly number of time steps --- for the same reasons as its original $\Lambda$CDM counterpart. Indeed, the mathematical proof of convergence, originally carried out in section~4.3 in~\cite{Rampf:2024uvj} (and for the KDK variant in their app.~A.2), trivially carries over to the present $kr$DDE cosmology, since the proof exploits the underlying ODEs for $D$ and $E$ that, again, remain invariant under the considered background change. However, just as in the original \BF\ construction, the actual LPT growth functions must be used and not approximations thereof, as otherwise numerical convergence would be inherently lost.

Apart from obvious modifications in the Friedmann equations, the upgrade of \BF\ (and the underlying LPT) from $\Lambda$CDM to $kr$DDE cosmologies requires refined initial data~\eqref{eqs:ICsODE-nut} when numerically solving for the growing-mode solutions for $D$ and $E$. For this, even tiny but nonzero radiation content must be retained in those ICs as otherwise spurious decaying modes are excited that blow up when approaching $a \to 0^+$. By contrast, with the correct initial data, derived and analysed in app.~\ref{app:Lin-Asy}, the underlying fluid description remains regular as $a \to 0^+$, extending the asymptotic consistency relationships (``slaving'') of ref.\,\cite{2015MNRAS.452.1421R} to cosmologies with nonzero radiation, thereby allowing LPT and the \BF\  integrator (in DKD form) to be initialised directly at $a=0$. The radiation-aware growth functions derived here can also be employed in conventional (high-order) LPT initial condition generators for $N$-body simulations, including those employing \BF\ with initialisation at later times. This option may be particularly relevant in code environments that do not (yet) support schemes for efficient suppression of spatial discreteness errors.

The above considerations also hold for the \textsc{FastPM} integrator, essentially since it belongs to the same family of integrators as \BF, and thus also \textsc{FastPM} can be readily employed to investigate the $kr$DDE model space. However, we do not recommend initialising \textsc{FastPM} at $a=0$ as its missing 2LPT contribution would necessitate a rather small initial time step, where discreteness induced transients could deteriorate the late-time solutions. Still, despite its mild shortcomings at earlier times and large scales, \textsc{FastPM} could become relevant when analysing the $kr$DDE cosmology in systems that are (almost) virialised, due to its symplectic nature (that comes with a bounded energy error for time-dependent Hamiltonians). 

Apart from structure growth tests and verifying \BF\ predictions against those based on the power-spectrum emulator of the \textsc{BACCO} project~(\autoref{sec:numerics}), we have demonstrated that their previously observed fast convergence~\cite{Rampf:2024uvj} carries over to $kr$DDE cosmologies. In particular, just as in the $\Lambda$CDM case, convergence of power-spectrum predictions of these $D$-time integrators is largely monotonic with the residual being pushed towards smaller scales when the number of time steps is increased. Monotonic convergence appears to be a favourable feature which is not necessarily shared with other fast simulation methods such as those based on the \textsc{COLA} framework.

Possibly the most promising application of \BF\ lies in its potential to substantially alleviate the computational bottleneck of simulation-based inference~(see, e.g., refs.~\cite{Cranmer:2019eaq,Modi:2023llw,SimBIG:2023ywd}). We have seen that \BF\ can deliver accurate predictions at the percent-level on the matter power spectrum up to scales $\sim1h/$Mpc with as few as five time steps, thereby making it an attractive avenue for inference pipelines that require large ensembles of simulations across broader cosmological parameter spaces. Notably, \BF\ could be in particular used for efficient training of field-level emulators in extended cosmologies, where existing emulators, to our knowledge, predict only the matter power spectrum.

Beyond $kr$DDE, an important extension of \BF\ is the inclusion of massive neutrinos through suitable backscaling techniques (e.g.\ \cite{Heuschling:2022rae}), for which the consistent treatment of background radiation developed here is a crucial prerequisite. We will address this extension in a forthcoming paper together with a light-cone analysis~\cite{BFmassivenu2026}. Another interesting avenue would be the inclusion of DDE perturbations. This could be particularly relevant for cosmologies involving a crossing of the phantom divide, for which dark-energy clustering could significantly affect structure growth (see e.g.\ refs.~\cite{Hassani:2019lmy,Blot:2026var}). Finally, the \BF\ and \fastpm\ construction applies not only to fast simulations of collisionless dark matter, described by Vlasov--Poisson, but also to Schr\"odinger--Poisson~(SP), by exploiting the correspondence between the two in the limit $\hbar\to 0$. Keeping $\hbar/m$ fixed within SP allows then to simulate efficiently wave-like dark matter phenomena, thereby providing fast integrators for SP; we will explore fast SP approaches in forthcoming works~\cite{RL2026,SenGupta+2026}. In principle, extending fast SP approaches to $kr$DDE cosmologies, including massive neutrinos, should be straightforward. These prospects highlight the flexibility of the developed framework and its potential for efficient simulations across a broad range of cosmological models and dynamical descriptions.

\acknowledgments
We thank Fabian Schmidt for comments on the manuscript.
CR and OH acknowledge support from the Croatian Science Foundation (grant IP-2025-02-1338) and the Austrian Science Fund (FWF, 10.55776/F101300), respectively. A substantial part of this work was undertaken by SJ in the context of his Master's thesis. The computational results have been achieved using the Austrian Scientific Computing (ASC) infrastructure.

\appendix

\section{Fluid equations in \texorpdfstring{$\fett{kr}$}{kr}DDE}\label{app:fluid-deriv}

Here we derive, in a concise way, the governing equations underlying the \BF\ construction. While related derivations exist in the literature (see e.g.\ \cite{Peebles:1980yev, 2015MNRAS.452.1421R, Carroll_2019, 2020moco.book.....D}), they are typically restricted to $\Lambda$CDM. The present treatment extends these results to a general $kr$DDE cosmology in such that all derivations do not rely on a specific dark-energy model. 

We begin in app.~\ref{app:total-fluid} with the governing fluid equations for which we employ a minimal relativistic framework: We assume the Newtonian limit of the matter fluid but couple it to radiation and dark energy through relativistic constraint equations. In app.~\ref{app:bg-eqs} we demonstrate that this description is consistent with general relativity at the background level. Equipped with these considerations, we derive the fluid equations at the level of fluctuations in app.~\ref{app:fluc-eqs}.

See app.~\ref{app:Lin-Asy} where we provide details about the initial conditions of the ODE system, and app.~\ref{app:LPT} for developing higher-order LPT solutions in $kr$DDE.

\subsection{Total fluid system}\label{app:total-fluid}

We consider a collisionless matter fluid formulated in physical coordinates $\fett r = a \fett x$. Assuming that space is permeated by spatially uniform dark-energy (DE) and radiation (r) components that interact only gravitationally, the governing fluid equations read  
\begin{subequations} \label{eqs:total-fluid-eqs}
\begin{align}
 \partial_t \fett{U}_{\rm m} + \fett{U}_{\rm m} \cdot \fett{\nabla_r} \fett{U}_{\rm m} &= - \fett{\nabla_r} \phi \,, \label{eq:Euler} \\
 \partial_t \rho_{\rm m} +\fett{\nabla_r} \cdot \left( \rho_{\rm m} \fett{U}_{\rm m}\right) &= 0 \,,  \label{equ:mass_cons} \\
  4\pi G \Big[ \rho_{\rm m} + \sum_{i= {\rm r, \DE}} (\bar \rho_{i} +  3 \bar p_i ) \Big]  &= \nabla_r^2 \phi \,. \label{eq:poisson}
\end{align}
\end{subequations}
Here, $\fett U_{\rm m}(\fett r,t)$ is the total matter velocity and $\rho_{\rm m}(\fett r, t)$ the total matter density, both including background contributions $H\fett r$ and $\bar \rho_{\rm m}$, respectively. The temporal evolution of the various background contributions follow from the local conservation of the total energy--momentum tensor $\nabla_\mu T^{\mu\nu}=0$. In the present case, this yields the decoupled continuity equations
\begin{subequations} \label{eqs:relat-eqs-bg}
\begin{align}
    \partial_t \bar \rho_{\rm m} + 3 H \bar \rho_{\rm m} = 0 \,,  \qquad
    \partial_t \bar \rho_{\rm r} + 4H \bar \rho_{\rm r} = 0 \,,  \qquad 
    \partial_t \bar \rho_\DE + 3H \bar \rho_\DE \left(1 + w_\DE \right) = 0  \,,
    \label{equ:contis}
\end{align}
where $w_\DE = \bar p_\DE/\bar{\rho}_\DE$ is the DE equation-of-state parameter, while the Hubble parameter $H=\dot a/a$ is governed by the Friedmann equations
\be \label{eq:Fried}
   H^2 = \frac{8\pi G}{3}(\bar \rho_{\rm r} + \bar \rho_{\rm m} + \bar \rho_\DE) - \frac{kc^2}{a^2} \,, \qquad 
  \dot H + H^2 = -\frac{4 \pi G}{3} \Big[ \bar \rho_{\rm m} + \sum_{i= {\rm r, \DE}} (\bar \rho_{i} +  3 \bar p_i ) \Big] \,,
\ee
\end{subequations}
which follow from Einstein's field equations (see e.g.\ \cite{Carroll_2019}). Here, $k$ denotes the spatial curvature.

\subsection{Background fluid equations}\label{app:bg-eqs}

Equations~\eqref{eqs:total-fluid-eqs} describe the evolution of the total fluid in physical coordinates. For reasons of consistency, these equations must be in accordance with the relativistic constraint eqs.~\eqref{eqs:relat-eqs-bg} when evaluated at the background level. This is achieved by setting $\rho_{\rm m}=\bar \rho_{\rm m}(t)$, $\fett{U}_{\rm m}=H(t) \,\fett r$, and $\phi = \bar \phi(\fett{r},t)$, thereby eliminating all fluctuations in the fluid variables. Plugging these ``background fluid variables'' into the three eqs.~\eqref{eqs:total-fluid-eqs}, one finds straightforwardly
\be \label{eqs:fluid-bg}
  \frac{\ddot a}{a} \fett r = - \fett{\nabla_r} \bar \phi\,, \qquad 
  \partial_t \bar \rho_{\rm m} + 3 H \bar \rho_{\rm m} = 0 \,,  \qquad
  4\pi G \Big[ \bar \rho_{\rm m} + \sum_{i= {\rm r, \DE}} (\bar \rho_{i} +  3 \bar p_i ) \Big]  = \nabla_r^2 \bar \phi \,.
\ee
The second equation coincides with the continuity equation~\eqref{equ:contis} for the background matter fluid. Furthermore, taking the $\fett{\nabla_r}$-divergence of the first equation in~\eqref{eqs:fluid-bg}, one can combine it with the third equation in~\eqref{eqs:fluid-bg}, thereby yielding the second Friedmann equation~\eqref{eq:Fried}.  \hfill $\blacksquare$

\subsection{Peculiar fluid equations}\label{app:fluc-eqs}

Here we consider also the fluctuations, for which we set
$\rho_{\rm m} = \bar \rho_{\rm m}(1 + \delta_{\rm m})$, $\fett{U}_{\rm m} = H\fett{r} + a\fett{u}_{\rm m}$ and $\phi = \bar{\phi} + \Phi$, where $\delta_{\rm m}, \fett u_{\rm m}$ and $\Phi$ denote the various fluctuation parts. Substituting these decompositions into~\eqref{eqs:total-fluid-eqs}, and using the background relations~\eqref{eqs:fluid-bg}, one obtains after some straightforward derivations
\begin{subequations} \label{eqs:pec-fluid-r}
\begin{align}
  \partial_t \fett{u}_{\rm m}  + 2H \fett{u}_{\rm m} + \left( H \fett{r} + a \fett{u}_{\rm m}\right) \cdot \fett{\nabla_r} \fett{u}_{\rm m}  &= - a^{-1}\fett{\nabla_r}\Phi   \,, \\
\partial_t \delta_{\rm m} + (1 + \delta_{\rm m})a \fett{\nabla_r} \cdot \fett{u}_{\rm m} + \left( H \fett{r} + a \fett{u}_{\rm m}\right) \cdot \fett{\nabla_r} \delta_{\rm m}  &= 0  \,, \\
 \fett \nabla_{\fett r}^2 \Phi &= 4 \pi G \bar \rho_{\rm m} \delta_{\rm m} \,,
\end{align}
\end{subequations}
where, importantly, the functional dependence is $\fett u_{\rm m} = \fett u_{\rm m}(\fett r, t)$ and $\delta_{\rm m} = \delta_{\rm m}(\fett r, t)$. 
To bring these equations into a more compact form, we change the functional dependencies of the fields from physical to comoving coordinates. For this, observe that for any field $\fett f(\fett r,t)=\fett f(a\fett x,t)$, one has the identity
\be
     \partial_t \fett f\big|_{\fett x~\text{fixed}} = \partial_t \fett f\big|_{\fett r~\text{fixed}} + H (\fett{r}\cdot \fett{\nabla_r}) \fett f\big|_{t~\text{fixed}} \,.
\ee
Defining furthermore $\fett u_{\rm m}(\fett r, t) := \fett u(\fett x, t)$ and $\delta_{\rm m}(\fett r, t) := \delta(\fett x, t)$ and converting the spatial derivatives according to $\fett{\nabla_r} = \fett{\nabla_x}/a$, eqs.~\eqref{eqs:pec-fluid-r} become 
\begin{subequations} \label{eqs:pec-fluideqs}
\begin{align} 
   \partial_t \fett{u} + (\fett{u}\cdot \nabx) \fett{u} + 2 H \fett{u}  &=  -a^{-2} \nabx\Phi  \,,   \\
   \partial_t \delta + \nabx \cdot[(1 + \delta)\fett{u}] &= 0 \,,  \label{eq:conti} \\
   \nabx^2 \Phi &=  \frac 3 2 H_0^2 \Omega_{\rm m0} \frac \delta a   \,,
\end{align}
\end{subequations}
where we used $\Omega_{\rm m}(t)=\bar{\rho}_{\rm m}/\bar \rho_{\rm c}$ with $\bar \rho_{\rm c}=3H^2/(8\pi G)$, such that $4\pi G \bar \rho_{\rm m} = (3/2) H_0^2 \Omega_{\rm m0} a^{-3}$. Equations~\eqref{eqs:pec-fluideqs} have been derived previously by ref.\,\cite{Peebles:1980yev} using an action-based approach, and by ref.\,\cite{2015MNRAS.452.1421R} following similar steps as outlined here, however, in both cases by assuming a $\Lambda$CDM Universe. Our derivation, in contrast, is valid for a $kr$DDE cosmology with general dark-energy background component. Furthermore, the above derivation also holds in the presence of other fluid species (such as massive neutrinos), with the addition that their density fluctuation(s) should be added into the source of the Poisson equation.

\section{Asymptotic consistency and initial conditions} \label{app:Lin-Asy}

Before considering nonlinear perturbative solutions to eqs.~\eqref{eqs:pec-fluideqs} that are at the core of the \BF\ construction, here we provide an asymptotic analysis. This task entails a linear analysis which is a prerequisite for identifying the growing-mode solutions (app.~\ref{app:lin-ana}). Building on this, we show in app.~\ref{app:asy-slaving} that the governing equations remain regular for arbitrarily short times without exciting decaying modes, provided suitable constraints~\eqref{eqs:slaving} are imposed on the initial conditions. Finally, in app.~\ref{app:ini}, we analyse the temporal domain over which the growth equations can be integrated and derive initial conditions for the linear growth function $D$, while app.~\ref{app:Easy} addresses the construction of initial conditions for the second-order growth function $E$. See app.~\ref{app:LPT} for constructing explicit perturbative solutions to eqs.~\eqref{eqs:pec-fluideqs} in Lagrangian coordinates up to third order.

\subsection{Linear analysis} \label{app:lin-ana}

By formally linearising the fields $\delta = \delta_1$ and $\fett u = \fett u_1$ and ignoring nonlinear effects, one combines eqs.~\eqref{eqs:pec-fluideqs} to obtain the well-known partial differential equation for the linear density fluctuation
\be \label{eq:PDE-delta1}
 \ddot \delta_1 + 2H \dot \delta_1 - \frac 3 2 H_0^2\Omega_{\rm m0}a^{-3} \delta_1 = 0 \,. 
\ee
The general solution of this equation contains two terms, the growing and decaying modes, each composed by a temporal coefficient and a space-dependent constant. Focusing on the temporal character of~\eqref{eq:PDE-delta1}, one obtains the {\it ordinary} differential equation for the growth factor $D=D(t)$, 
\be \label{eq:ODE-D-app}
  \ddot D + 2 H \dot D - \frac 3 2 H_0^2\Omega_{\rm m0} a^{-3} D = 0 \,.
\ee
To solve this ODE one needs to specify the cosmology entering explicitly through $H$, which for the employed $kr$DDE cosmology can be written as
\be \label{eq:Fried2}
  \left( \frac{\dot{a}}{a} \right)^2 = H_0^2\Omega_{\rm{m0}} \left(\fr a^{-4} +  a^{-3} + \fk a^{-2} + \frac{\Omega_\DE}{\Omega_{\rm m0}} \right) \,,
\ee
where $f_{i0} = \Omega_{i0}/\Omega_{\rm{m0}}$ for $i = ({\rm r,k})$, and, in the case of the CPL parametrisation 
\be
  \Omega_{\DE} = \Omega_{\DE 0} a^{-3(1+w_0+w_a)} {\rm e}^{3w_a(a-1)} \,.
\ee
We now transform the temporal derivatives in~\eqref{eq:ODE-D-app} according to $\partial_t = \dot a \partial_a$ while substituting $\dot a$ from~\eqref{eq:Fried2}. Using this while employing the CPL parametrisation, eq.~\eqref{eq:ODE-D-app} becomes
\begin{align} \label{eq:D-ODE-a-time}
    \boxed{ \Bigg[ 1 + f_{\rm k0}a + \frac{f_{\rm r0}} a   + \frac{\Omega_{\DE}}{\Omega_{\rm m0}}a^3 \Bigg] D''
     + \Bigg[ \frac 3 2 + \frac{f_{\rm r0}} a + 2 f_{\rm k0}a
       + 3 \frac{\Omega_{\DE}}{\Omega_{\rm m0}}a^3 + \frac 1 2 \frac{\Omega_{\DE}'}{\Omega_{\rm m0}}a^4 \Bigg] \frac{D'} a
       - \frac{3}{2} \frac D {a^2} = 0 } \,,
\end{align}
where a prime denotes here differentiation w.r.t.\ $a$. 
While eq.~\eqref{eq:D-ODE-a-time} admits exact solutions in limiting cases when some of the parameters $\Omega_{i0}$ vanish~\cite{Demianski:2005is}, analytical solutions for the general case are not known. In app.~\ref{app:ini} we derive power-series solutions to eq.~\eqref{eq:D-ODE-a-time} that we use to specify the initial data of the ODE system~\eqref{eq:ODE-D} and~\eqref{eq:ODE-E}, entering the \BF\ construction with growing-mode ICs.

For the subsequent numerical integration, as  implemented in \textsc{Disco-DJ}, it is advantageous to reformulate the ODE system using $\ln (a)$ as the time variable (see e.g.\ \cite{Percival:2005vm}). This choice provides a more uniform sampling and improves numerical stability and accuracy without requiring excessively small step sizes. In practice, we find that $\mathcal O(10^4)$ integration steps in $\ln( a)$-time are sufficient to obtain highly accurate solutions for the growth functions across the full temporal range considered.

\subsection{Asymptotic behaviour of fluid system for short times}  \label{app:asy-slaving}

In the present work, we employ backscaled initial conditions~\eqref{eq:backscaling} which require \BF\  --- and LPT to begin with --- to be initialised in the growing mode \cite{Michaux:2020yis, List:2023jxz, Rampf:2024uvj}. From a numerical perspective, this requirement is also natural: In $N$-body simulations, particles are initialised close to a homogeneous configuration, and their subsequent evolution is driven by growing perturbations. 

Such a setup demands that the underlying system of equations remains asymptotically well behaved at early times, ensuring that decaying modes are not excited. This requires identifying a suitable time variable~$T$ and determining the conditions on the fields such that all terms in the equations remain finite in the limit $T \to 0^+$.

The just described requirements have been historically referred to as {\it slaving conditions}, and have been established for Einstein--de Sitter~\cite{Frisch:2001vw,Brenier:2003xs} and $\Lambda$CDM cosmologies~\cite{2015MNRAS.452.1421R}. In the presence of radiation, it has been (incorrectly) argued that a consistent slaving construction does not exist, due to the dominant $a^{-4}$ background contribution at early times that could not be compensated~\cite{2015MNRAS.452.1421R}. In the following, we demonstrate that a well-defined slaving argument can in fact be formulated also in this case, and extend it to a cosmology including curvature and radiation, while neglecting dark energy since it should not dominate the early-time dynamics.

To investigate the well-posedness of the underlying equations at arbitrarily short times, we adopt the scale factor $a$ as time variable while converting derivatives according to $\partial_t = \dot a \partial_a$. Using eq.~\eqref{eq:Fried2} to substitute for~$\dot a$ while setting $f_\DE =0$, 
eqs.~\eqref{eqs:pec-fluideqs} can be written as 
\begin{subequations} \label{eqs:fluid-atime}
\begin{align}
    \left( \fr + a  + \fk a^2 \right) \left[ \partial_a \fett v  + \fett v \cdot \fett{\nabla_x} \fett v\right] 
    &= - \frac{3}{2a} \left( a + \nicefrac{2}{3} \fr \right)
        \left[ \fett v + \fett{\nabla_x} \varphi \right]
        - 2 \fk a \fett v \,,  \label{eq:Euler-atime}  \\
    \partial_a \delta + \fett{\nabla_x} \cdot \left[ (1+\delta) \fett v \right] &= 0 \,, \\
    \nabla_{\fett x}^2 \varphi &= \frac{\delta}{a+\nicefrac{2}{3} \fr} \,, \label{eq:Poiss-atime}
\end{align}
\end{subequations}
where we have introduced the new velocity variable~$\fett v$, defined through $\fett u(\fett x,t) = \dot a \fett v(\fett x, a)$.

Observe that all terms in~\eqref{eq:Euler-atime} involving $\fk$ are decorated with polynomials in $a$ and are therefore manifestly regular in the limit $a \to 0$; hence these curvature terms could be ignored in the present asymptotic analysis (the same argument also applies for the complementary asymptotic analysis with a cosmological constant \cite{2015MNRAS.452.1421R}). In contrast, the explicit $1/a$ factor on the right-hand side of eq.~\eqref{eq:Euler-atime} signals a potential singularity at $a=0$, unless the corresponding numerator vanishes identically. This requirement leads to the first of the two slaving conditions
\begin{subequations} \label{eqs:slaving}
\be \label{eq:first-slave}
  \fett v^{\rm ini} + \fett{\nabla_x} \varphi^{\rm ini} = \fett 0 \,,
\ee
where ``ini'' denotes evaluation at $a=0$. Furthermore, the Poisson equation~\eqref{eq:Poiss-atime} contains the denominator $a+\nicefrac{2}{3} \fr$ that --- even for nonzero $\fr$ as assumed here --- indicates potentially ``asymptotic inconsistencies'' if not properly regularised. To explain this point, we consider the Eulerian divergence of the term $\fett v + \fett{\nabla_x} \varphi$ from~\eqref{eq:Euler-atime}, which must vanish exactly at $a=0$ and, by continuity, should only deviate from this initial state in an analytic (smooth) fashion. Imposing the vanishing of this divergence and considering the continuity equation together with~\eqref{eq:Poiss-atime}, one finds $\partial_a \delta=\delta/(a+2/3 \fr) + hot$, where $hot$ stands for higher-order (nonlinear) terms that are suppressed at early times. Integrating this last equation in time one finds $\delta \propto (2\fr/3 +a) + hot$ which, importantly, contains the constant term $2\fr/3$ that cannot be neglected for asymptotic consistency when $a \to 0^+$. Hence, we arrive at the second slaving condition, imposing
\be \label{eq:second-slave}
  \delta^{\rm ini} = \frac{2}{3} \fr\, \nabla_{\fett x}^2 \varphi^{\rm ini}
\ee
\end{subequations}
initially. We remark that condition~\eqref{eq:second-slave} can alternatively be obtained by linearising the system~\eqref{eqs:fluid-atime} in the limit $\fk = 0 = f_\DE$. In that case, one recovers the well-known Mészáros equation for $\delta_1$, whose growing-mode solution is given by $\delta_1 \propto (a + 2\fr/3)$; see e.g.\ \cite{Demianski:2005is,2020moco.book.....D}. The novelty of the present analysis lies in the combined constraints~\eqref{eqs:slaving} that ensure that decaying modes to~\eqref{eqs:fluid-atime} are not excited.

In the limit $\fr \to 0$, our results agree with the slaving conditions for a standard $\Lambda$CDM Universe~\cite{2015MNRAS.452.1421R}, as expected. For nonzero and even arbitrarily small values of $\fr$, in contrast, employing the present slaving conditions is crucial when initialising the ODE system~\eqref{eq:ODE-D} and~\eqref{eq:ODE-E} in the growing mode; see \autoref{fig:DandEofa} in the main text where we show (with faint lines) the consequences when ignoring the constant mode $\fr$.

\subsection{Initial conditions and initialisation time} \label{app:ini}

Here we focus on analytical growing-mode solutions of eq.~\eqref{eq:D-ODE-a-time}, with the aim of constructing accurate initial data for the numerical integration of the ODE system. This task involves two intertwined questions, (1) determining the appropriate form of the initial data such that decaying modes are not excited, and (2) identifying a suitable initialisation time window.

To tackle both tasks, we seek power-series solutions in $a$, motivated by the fact that such expansions are well suited to describe the early-time regime, where the dynamics is dominated by radiation, matter and curvature. In contrast, dark energy constitutes a late-time effect and should be subdominant in the limit $a \ll 1$. Even more, for general dark-energy parametrisations such as CPL, the resulting time dependence prevents the construction of simple analytic series solutions. To overcome this, we approximate the background cosmology at early times by a $kr\Lambda$CDM model, retaining radiation and curvature contributions while treating dark energy as constant, i.e., $\Omega_\DE \simeq \Omega_{\DE0}$. This approximation captures the relevant early-time physics and provides a controlled setting in which accurate power-series solutions can be constructed.

With these considerations in mind, we seek a power-series solution for the linear growing mode
\be \label{eq:D+Ansatz}
   D = \sum_{n=0}^\infty d_n a^n \,, \qquad  |a| < R_\star \,,
\ee
where $d_n$ are numerical coefficients and $R_\star>0$ denotes the radius of convergence of the series, both being determined below.
The coefficients $d_n$ determine the explicit form of the growing-mode solution, while the convergence radius $R_\star$ sets an upper bound on the admissible initialisation time $a=a_{\rm ini}$, thereby addressing the aforementioned tasks~(1) and~(2), respectively. In practice, we choose $a_{\rm ini} \ll R_\star$ to be sufficiently small to suppress truncation errors from neglected higher-order terms.

We first determine the $d_n$ coefficients and subsequently address the disc of convergence of the resulting series~\eqref{eq:D+Ansatz}. For this, observe that each term in eq.~\eqref{eq:D-ODE-a-time} can be written as $a^i D^{(j)}$ times a numerical coefficient, where $i$ is an integer and ``$(j)$'' denotes the $j$th $a$-time derivative. Using the {\it Ansatz}~\eqref{eq:D+Ansatz}, such a term becomes $\sum_k a^i d_k a^{k-j} k!/(k-j)!$. Applying this procedure to all terms in eq.~\eqref{eq:D-ODE-a-time}, and appropriately shifting summation indices, one can match powers of~$a$ globally. Dividing out the common $a$-dependence then yields the following recursive relation for the coefficients ($n\geq 0$)
\begin{align}
    \boxed{ \fr d_{n+1} = \frac{1-n}{(n+1)^2} \left[\left(n+\frac{3}{2}\right)d_n + n\fk d_{n-1} + (n-3)f_{\DE0}d_{n-3} \right] } \,.
    \label{eq:rec-krLCDM}
\end{align}
Here $d_i = 0$ for $i < 0$ by definition and, based on the considerations of app.~\ref{app:asy-slaving}, we have $d_0 = 2\fr/3$ and $d_1 = 1$ for a $kr\Lambda$CDM model. Using these as starting points, arbitrary high-order coefficients can be swiftly generated. The first terms in the series are
\begin{align}
    D= \frac{2f_{\rm r0}}{3} + a 
  - \frac{2f_{\rm k0}}{9 f_{\rm r0}} a^3
   + \frac{f_{\rm k0}}{8 f_{\rm r0}^2} a^4 
   + \frac{128 f_{\rm k0}^2 f_{\rm r0}-99 f_{\rm k0} -144f_{\DE0}\fr^2}{1200 f_{\rm r0}^3} a^5 + \mathcal O(a^6) \,. \label{eq:krLCDM_series}
\end{align}
We remark that the recursive relation~\eqref{eq:rec-krLCDM} also holds for the case $\fr = 0$, which identically sets its l.h.s.\ to zero; subsequent shifting of the indices $n \to n+1$ then leads to the reduced recursive relation for the case $\fr =0$:
\be
  d_{n+1} = - \frac{(n+1) \fk d_n + (n-2) f_{\DE0} d_{n-2}}{n+5/2} \,, \qquad n \geq 1 \,.
\ee
This last recursive relation specifically entails the well-known $\Lambda$CDM solution $D = a -(2/11)  a^4 f_{\DE0} + \mathcal O(a^7)$ or $k$CDM solution $D = a - (4/7) \fk a^2 + \mathcal O(a^3)$; see e.g.\ ref.\,\cite{Demianski:2005is}.

Now we address task (2) and determine the radius of convergence $R_\star$. For this we employ d'Alembert's ratio test which states that 
\be \label{eq:ratio-test}
   \frac{1}{R_\star} = \lim_{n \to \infty} \left| \frac{d_n}{d_{n-1}} \right|  \,,
\ee
provided that the limit exists. To elucidate this, we perform a standard Domb--Sykes analysis where ratios $d_n/d_{n-1}$ are plotted against $1/n$. Provided that these ratios settle into a regular (linear) behaviour, one can extrapolate to the $y$-intercept corresponding to $1/n \to 0$, thereby inferring the radius of convergence.

\begin{figure}[t]
    \centering
    \includegraphics[width=0.57\linewidth]{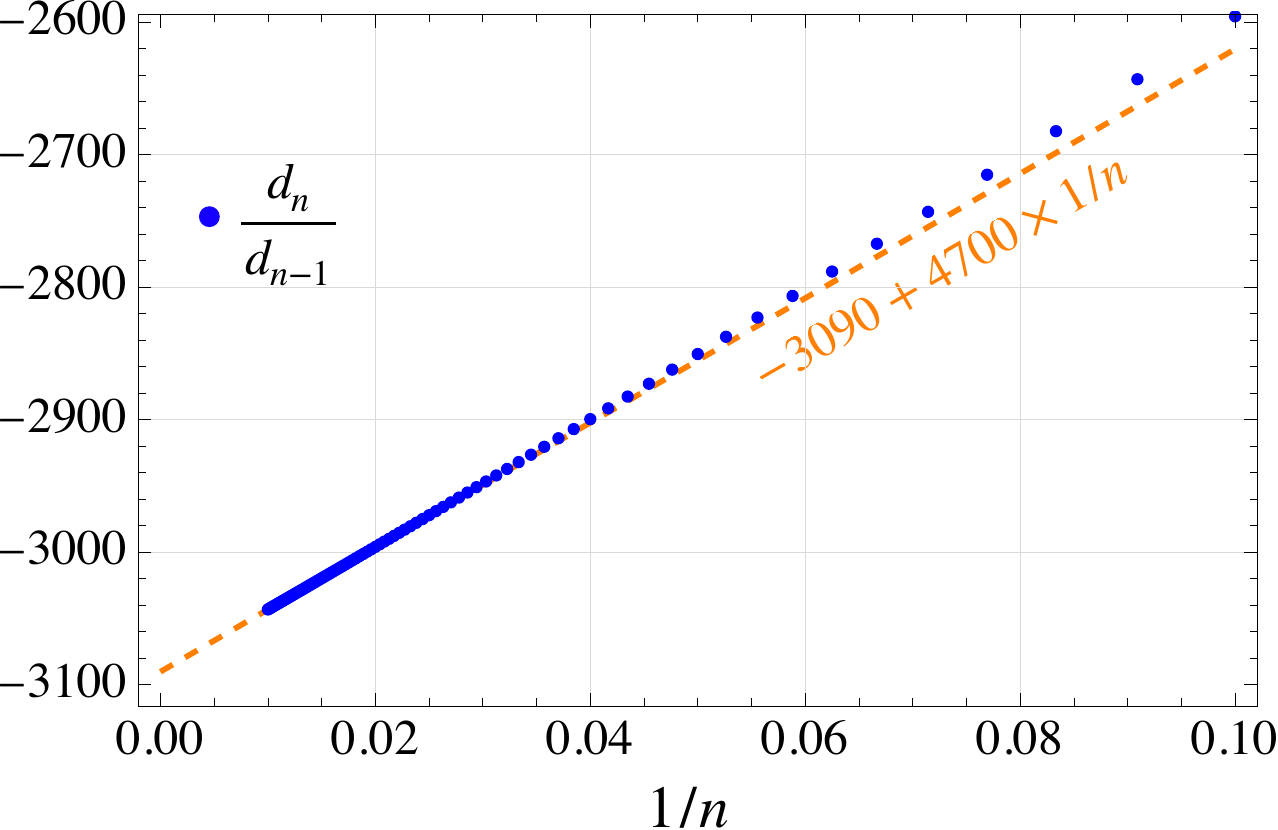}
    \caption{Domb--Sykes plot for the $kr$DDE cosmology (\autoref{tab:models}), showing the ratios $d_n/d_{n-1}$ as a function of $1/n$. The linear behaviour at large $n$ allows for an extrapolation to $1/n \to 0$, yielding accurate estimates on the radius of convergence for the series~\eqref{eq:krLCDM_series}, which in the present case is $R_\star \simeq 1/|-3090.31| \simeq 0.000324 \simeq \fr$.} 
    \label{fig:DS_krLCDM}
\end{figure}

In \autoref{fig:DS_krLCDM} we show the Domb--Sykes plot for the case of the $kr$DDE cosmology (\autoref{tab:models}), based on the first 100 coefficients $d_n$ as determined through~\eqref{eq:rec-krLCDM}. For $n \gtrsim 25$, the ratios settle into a linear trend; using the coefficients $n=90-100$ for a linear model fit and extrapolating to $n\to\infty$, we obtain $-1/3090.31 \simeq - 0.000324$, which agrees well with the present value of $-\fr \simeq - 0.000324$. This indicates a convergence-limiting singularity located on the negative time axis, which in turn constrains the disc of convergence of the series~\eqref{eq:krLCDM_series} to $|a| < R_\star$.

The above numerical result only holds for the specific choices of parameters used for the $kr$DDE cosmology, however can be straightforwardly generalised. For this, we divide the recursive relation~\eqref{eq:rec-krLCDM} by $d_n$, leading first to
\be
   \fr \frac{d_{n+1}}{d_n} = \frac{1-n}{(n+1)^2} \left[\left(n+\frac{3}{2}\right) + n\fk \frac{d_{n-1}}{d_n} + (n-3)f_{\DE0} \frac{d_{n-3}}{d_{n-2}} \frac{d_{n-2}}{d_{n-1}} \frac{d_{n-1}}{d_n} \right] \,,
\ee
where the last term has been factorised to make the following steps more explicit. Taking from this equation the limit $n\to \infty$ while assuming that the sign-dependent limit $1/a_\star = \lim_{n \to \infty} d_n/d_{n-1}$ exists, we find
\be \label{eq:exact-limit}
  \fr + a_\star + \fk a_\star^2 + f_{\DE0} a_\star^4  = 0  \,.
\ee
Interestingly, this condition amounts to finding the (closest) root(s) of $a^4 H^2 \stackrel ! = 0$, thereby revealing the origin of the convergence-limiting singularities of the series representation~\eqref{eq:D+Ansatz}.
For $\fr \neq 0$, eq.~\eqref{eq:exact-limit} is a fourth-order equation in $a_\star$ that can be exactly solved; the solution is however lengthy, therefore we choose to only state its approximate but sufficiently accurate result, reading ($\fr > 0 \land [f_{\rm DE0} > 0 \lor f_{\rm k0} > 0]$)
\be \label{eq:conv}
  a_\star \simeq - \fr \,,
\ee
implying that $R_\star \simeq \fr$.  Notably, this result is largely insensitive to curvature and dark-energy contributions. We have verified this behaviour numerically over a wide range of parameter values, finding that it holds to within two significant digits for $\Omega_{\rm k0} < 0.1$. This result reflects the fact that radiation dominates the analytic structure of the solution at early times. Note that in the limiting case of a universe with only matter and radiation ($\fk =0$ and $f_{\DE0} = 0$), the linear growing mode reduces to the exact M\'esz\'aros solution $D= (2/3)\fr + a$, valid at all times, implying $a_\star = \infty$; this is not in contradiction with the above derivation of eq.~\eqref{eq:exact-limit}, since the ratio limit does not exist in this particular case.

Finally, one may wonder if higher-order terms in the $D(a)$ expansion of eq.~\eqref{eq:krLCDM_series} become relevant when $\fr$ is set to tiny but non-zero values, due to the appearance of increasingly inverse powers of $\fr$. However, by virtue of~\eqref{eq:conv}, setting $0< \fr \ll 1$ to smaller values reduces also the radius of convergence of the series, such that higher-order effects become actually entirely negligible in the regime of validity. For example, for $\fr = 0.000324$ as chosen in our $kr$DDE settings, where initial data for the ODE~\eqref{eq:D-ODE-a-time} is specified at {$a_{\rm ini} = 10^{-6}~[ 10^{-3}$ for the false ICs in \autoref{sec:growth}], using the first-order approximation~\eqref{eqs:ICsODE-nut} instead of the full series~\eqref{eq:krLCDM_series} leads to truncation errors of order $10^{-18}~[10^{-9}]$. By contrast, if $\fr$ is set to larger --- and vastly unrealistic values that are not currently preferred by observations --- higher-order effects in $D(a)$ will become important and thus should be included when initialising its~ODE.

Concluding, the ODE system~\eqref{eq:ODE-D} and~\eqref{eq:ODE-E} can safely be initialised at $a = a_{\rm ini} \ll \fr$, which ensures that the series representation~\eqref{eq:krLCDM_series} is well converged already at low truncation orders (provided $0 < \fr \lesssim 10^{-3}$). In practice, we set $a_{\rm ini} = 10^{-6}$ for which it suffices to retain only the first two terms in~\eqref{eq:krLCDM_series}, while suppressing truncation-order/remainder effects to well below double-precision accuracy.

\subsection[Asymptotic considerations and initial conditions for $E$]{Asymptotic considerations and initial conditions for $\fett E$}\label{app:Easy}

Here we analyse the asymptotic consistency for the 2LPT growth function~$E$, which in turn could provide insights on selecting appropriate initial data when numerically integrating its ODE~\eqref{eq:ODE-E}. In the radiation-free case, these considerations lead to well-known EdS-like initial conditions that should hold for DDE cosmologies and nonzero curvature to a good approximation. For nonzero radiation content, however, this analysis has not yet been done in the literature, and turns out to be important in order to not excite unwanted long-lived decaying modes in~$E$.

We begin with eq.~\eqref{eq:ODE-E} and transform it to $a$-time, which leads straightforwardly to
\be \label{eq:E-ODE-atime}
     \hat R_{aa} E- \frac{3}{2} \frac {E-D^2} {a^2} = 0  ,
\ee
where we have defined the operator
\be \label{eq:Raa}
  \hat R_{aa} := \Bigg[ 1 + f_{\rm k0}a + \frac{f_{\rm r0}} a   + \frac{\Omega_{\DE}}{\Omega_{\rm m0}}a^3 \Bigg] \partial_{aa}
     + \Bigg[ \frac 3 2 + \frac{f_{\rm r0}} a + 2 f_{\rm k0}a
       + 3 \frac{\Omega_{\DE}}{\Omega_{\rm m0}}a^3 + \frac 1 2 \frac{\Omega_{\DE}'}{\Omega_{\rm m0}}a^4 \Bigg] \frac{\partial_a} a  \,.
\ee
We solve eq.~\eqref{eq:E-ODE-atime} at early times by assuming $f_{\DE} = f_{\DE0}$ and the {\it Ansatz}
\be
  E(a) = \sum_{n=0}^\infty e_n a^n \,,
\ee
Plugging this into eq.~\eqref{eq:E-ODE-atime} and using the above solution~\eqref{eq:krLCDM_series} for $D= \sum_{n=0}^\infty d_n a^n$, one finds the recursive relation for the coefficients~$e_n$ to be
\begin{align} \label{eq:rec-E}
- f_{\rm r0}n^2 e_n &= 
 (n-2)\left(n+\frac{1}{2}\right)e_{n-1}
+ f_{\rm k0}(n-1)(n-2)e_{n-2}
\nonumber\\
&\quad + f_{\DE0}(n-4)(n-2)e_{n-4}
+ \frac{3}{2}\sum_{j=0}^{n-1}d_j d_{n-j-1} \,.
\end{align}
The first few terms in $E$ read
\begin{align} \label{eq:E(a)withC}
    E(a) = C_E + \left( \frac{3C_E}{2f_{\rm r0}} - \frac{2f_{\rm r0}}{3} \right) a -\frac{1}{2} a^2 
    + \left( \frac{1}{36f_{\rm r0}} + \frac{4f_{\rm k0}}{27}
       - \frac{f_{\rm k0} C_E}{3f_{\rm r0}^2} \right) a^3 + O(a^4) \,,
\end{align}
where $C_E := e_0$ is a constant that has yet to be determined, see below.
For later usage, it is also convenient to express $E$ as a function of $D$ (eq.~\ref{eq:krLCDM_series}) using series inversion, leading to 
\begin{align} \label{eq:EofD}
E(D) = \frac{52f_{\rm r0}^2}{243}
     + \left( \frac{3C_E}{2f_{\rm r0}}
     + \frac{f_{\rm r0}}{27} \right) D
     - \frac{5}{9} D^2
     + \frac{D^3}{36f_{\rm r0}}
     + \mathcal{O}(a^4(D))\,,
\end{align}
where, noticeably, the terms $\sim \fk$ drop out up to the given expansion order. Also, in passing, we remark that the recursive relation~\eqref{eq:rec-E}  encompasses the known $\Lambda$CDM result for $\fr = 0 =\fk$ \cite{Fasiello:2022lff,Rampf:2022tpg}, reading $E(D) = -(3/7)D^2 - (3/1001)f_{\DE0}D^5 + \mathcal O(D^8)$ after series reversion, valid for the fastest growing mode. Furthermore, eq.~\eqref{eq:E-ODE-atime} has an exact analytical solution for a radiation dominated universe (that can be expressed by Legendre polynomials). Invoking its regularity for $a \to 0^+$ removes the decaying mode, while expanding the non-decaying parts about $a=0$ yields the solution in accordance with eq.~\eqref{eq:E(a)withC} in the limiting case $\fk = 0 = f_{\DE}$. Importantly, by a suitable choice of~$C_E$, one can eliminate either the constant term or the term linear in $a$ in eq.~\eqref{eq:E(a)withC}, but not both, as this would yield a solution that is in conflict with the underlying differential equation~\eqref{eq:E-ODE-atime}.

Now we return to the constant~$C_E$ and examine whether it could be fixed using the asymptotic consistency conditions~\eqref{eqs:slaving} evaluated at second order in perturbation theory (without radiation this is not required as $\lim_{a \to 0^+}E(a) \to 0$ for the growing mode). For this, we again consider eqs.~\eqref{eqs:fluid-atime} and specifically focus on the quantity $\fett v + \nabx \varphi$ on its r.h.s.\ that needs to vanish initially. In Lagrangian coordinates, using $\fett v = \partial_a \fett x$, this statement reads 
\be
  ( \partial_a \fett x + \nabx \varphi )|_{a \to 0}= 0 \,, \qquad \nabla_x^2 \varphi = \left. \left( \frac{\delta}{a+ 2\fr/3} \right) \right|_{a \to 0} \,.
\ee
Taking the Eulerian divergence and plugging in the formal LPT solution together with $\delta = 1/J -1$ (see also the following section), one finds
\be
 \left(  - D' \varphi_{,ll}^{\rm ini} - D D' \varphi_{,ij}^{\rm ini} \varphi_{,ij}^{\rm ini} + E'\mu_2 + \frac{1}{2\fr/3}  
  \left. \left[ \frac{1}{1- D\varphi_{,ll}^{\rm ini} +(D^2+ E) \mu_2 } -1 \right] \right) \right|_{a \to 0} +\mathcal O(3)= 0 \,.
\ee 
Evaluating everything in perturbation theory together with eq.~\eqref{eq:krLCDM_series}, we then find
\be
  \left( \varphi_{,ll}^{\rm ini}\varphi_{,mm}^{\rm ini} - \varphi_{,lm}^{\rm ini}\varphi_{,lm}^{\rm ini} \right) \left[ \frac{2\fr}{3} - \frac{D^2(0)+E(0)}{4\fr/3}
  +\frac{E'(0)}{2 }\right] +\mathcal O(3) = 0  \,.
\ee
This equality is satisfied for any $C_E$ due to a complete cancellation of the square bracketed terms. Hence, we cannot use this condition to fix $C_E$.

The above considerations indicate that 2LPT solutions for a wider class of $C_E$ settings are permissible, and thus, the same is true for the \BF\ construction. However, we note that, in principle, one could attempt to fix $C_E$ according to a suitable second-order Einstein--Boltzmann solution~\cite{Pettinari:2013he}, but we believe that this goes beyond the scope of the present work. More importantly, the excitation of decaying modes in $E$ is suppressed for any $C_E$, thereby allowing to initialise 2LPT and \BF\ directly at the Big Bang.

Having the above considerations in mind, we choose to set $C_E=0$ in eq.~\eqref{eq:E(a)withC} implying $E(0)=0$, i.e., we set the second-order displacement initially to zero. Using this fixing, we obtain
\begin{align}
  \label{eq:Easy}
E(a) &= - \frac{2f_{\rm r0}}{3}a -\frac{1}{2}a^2 + \left( \frac{1}{36\fr} + \frac{4f_{\rm k0}}{27} \right) a^3 + \mathcal O(a^4)  
\intertext{in $a$-time, and}
 E(D) &= \frac{52f_{\rm r0}^2}{243}
     +\frac{\fr}{27} D
     - \frac{5}{9} D^2
     + \frac{D^3}{36f_{\rm r0}}
     + \mathcal{O}(a^4(D))
\end{align}
when expressed using $D$ as a time variable.

Equation~\eqref{eq:Easy} could be used to initialise the numerical integration of the ODE for $E$ (equation~\ref{eq:ODE-E}) at early times when the radiation content is nonzero, while for the case $\fr=0$ we recommend initialising the ODE for $E$ with the usual EdS approximation ($E(a)=-[3/7]a^2$). In practice, we use the approximation $E(a) \simeq - (2f_{\rm r0}/3)a -(3/7)a^2$ instead which notably employs the said EdS approximation in the quadratic term. Note that for $\fr\neq0$, this expression requires for the initialisation time $a_{\rm ini} \ll \fr$. The advantage of this prescription is that (1) it avoids the need to distinguish between vanishing and non-vanishing radiation content, while introducing a numerical error that we found to be entirely negligible; and (2) it provides a branch-free and differentiable initialisation that is particularly convenient for just-in-time (JIT) compilation in frameworks such as \texttt{JAX}~\cite{jax2018github} as employed in \texttt{Disco-DJ}~\cite{hahn2023disco,List:2025fpw}.

\section{Lagrangian perturbation theory in \texorpdfstring{$\fett{kr}$}{kr}DDE}\label{app:LPT}

Equipped with the linear and asymptotic analysis from app.~\ref{app:Lin-Asy}, we now consider perturbative solutions in Lagrangian perturbation theory (LPT) up to third order (and beyond), valid for $kr$DDE cosmologies. Since many technical steps in the derivation are standard~\cite{1992MNRAS.254..729B, 1992ApJ...394L...5B,1994MNRAS.267..811B, Bernardeau:2001qr, Rampf:2021rqu}, we only sketch them and instead focus on the key novel aspect: the construction of growing-mode LPT solutions in the presence of radiation, which, to our knowledge, has not been systematically addressed in the literature.

We have seen that, in Eulerian space, selecting growing-mode solutions for the linear density fluctuations requires a non-vanishing density contrast at $a=0$ --- a condition that should also hold in Lagrangian space. There are several ways to construct a non-vanishing $\delta^{\rm ini}$ in Lagrangian space \cite{1992MNRAS.254..729B,Rampf:2012xa, 2021MNRAS.503..406R}. In the presence of radiation, however, we find it convenient to adopt a slightly non-standard approach. Specifically, we introduce Lagrangian coordinates~$\fett q$ via the map $\fett q \mapsto \fett x(\fett q, t)$ defined through the standard relation $\fett u = \dd \fett x / \dd t$. Unlike the standard scenario, however, we allow for a non-zero initial displacement such that $\fett x(a\!=\!0) \neq \fett q$. Based on the linear analysis in Eulerian coordinates and for reasons of continuity, we expect that, for arbitrarily short times, that the corresponding Lagrangian solution should read $\fett x = \fett q - D \nabq \varphi^{\rm ini} +hot$ where, crucially, $D(a=0) = 2\fr/3$. Indeed, using the standard rule of mass conservation, $\delta = 1/J - 1 = D \nabla^2 \varphi^{\rm ini} + hot$, where $J$ denotes the Jacobian of the transformation, this ensures that the required initial condition at $a=0$ is satisfied.

Having these considerations in mind, we are ready to begin with the Lagrangian analysis. For this, we express eqs.~\eqref{eqs:pec-fluideqs} in Lagrangian coordinates, using the above definitions,
\begin{align} \label{eq:lag-mixed}
  \ddot {\fett x} + 2 H \dot {\fett x} &=  -\frac{1}{a^2} \nabx \Phi  \,,  \qquad 
   \nabx^2 \Phi = \frac{3}{2a}H_0^2\Omega_{\rm m0}\left( \frac1 J-1\right) \,, \qquad 
    \nabq x_l \times \nabq \dot x_l = \fett 0 \,. 
\end{align}
Here, the $kr$DDE background cosmology~\eqref{eq:Fried2} enters implicitly through the appearing factors of $a$ and $H$. The last equation in~\eqref{eq:lag-mixed} stems from the Eulerian constraint $\nabx \times \fett u =\fett 0$ and is a necessary condition for selecting growing-mode solutions; see refs.~\cite{Rampf:2012xa, Zheligovsky:2013eca, 2015MNRAS.452.1421R, Matsubara:2015ipa} for details and derivations.

As is standard in Lagrangian analysis, the first two equations in~\eqref{eq:lag-mixed} can be combined into a single one by taking the Eulerian divergence from the former. Assuming that shell-crossing has not occurred, converting the remaining Eulerian derivative according to $\nabla_{x_i} = (\nabla_{x_i} q_j)\nabla_{q_j}$, with $\nabla_{x_i} q_j =\varepsilon_{ikl} \varepsilon_{jmn} x_{k,m} x_{l,n}/(2J)$, and multiplying the equation by the Jacobian $J =\det[\delta_{ij}+\psi_{i,j}]$, one finds the following equations for the displacement field $\fett \psi  = \fett x - \fett q$,
\be \label{eqs:main-lag-evo}
   \left[ (1+\psi_{l,l}) \delta_{ij}  - \psi_{i,j} + \psi_{i,j}^{\rm c} \right] \left( \ddot \psi_{j,i} + 2H \dot \psi_{j,i} \right) = \frac{3}{2} H_0^2 \Omega_{\rm m0} a^{-3} (J-1) \,,
\qquad
   \varepsilon_{ijk} x_{l,j} \dot x_{l,k} = 0 \,.
\ee
Here, $\varepsilon_{ijk}$ is the Levi--Civita symbol, and $\psi_{i,j}^{\rm c}=(1/2) \varepsilon_{ilm}\varepsilon_{jpq} \psi_{p,l}\psi_{q,m}$. These two equations constrain respectively $\nabq \cdot \fett \psi =: \mu_1$ and $\nabq \times \fett \psi =: \fett A$ of the displacement~$\fett \psi$, where the latter can be constructed from the Helmholtz decomposition
\be
  \fett \psi = \nabla^{-2} \left( \nabq \mu_1 - \nabq \times \fett A \right) \,.
\ee
To seek solutions to~\eqref{eqs:main-lag-evo}, one 
imposes for the Lagrangian displacement field $\fett \psi = \fett x -\fett q$,
\be \label{eq:Ans-Disp}
   \fett \psi = \epsilon\fett \psi^{(1)} + \epsilon^2 \fett \psi^{(2)} + \ldots
\ee
where $\epsilon$ is a bookkeeping parameter of the expansion that will be set to unity later on.

\subsection[First-order solution in \texorpdfstring{$kr$}{kr}DDE]{First-order solution in \texorpdfstring{$\fett{kr}$}{kr}DDE}

Substituting~\eqref{eq:Ans-Disp} into the rightmost equation of~\eqref{eqs:main-lag-evo} at order $\epsilon^1$ and integrating in time, while assuming the vanishing of the initial vorticity as required by eq.~\eqref{eq:first-slave}, one finds immediately $\nabq \times \fett \psi^{(1)} = \fett 0$ and thus $\fett \psi^{(1)} = \nabq \chi^{(1)}(\fett q, t)$. To determine the appearing potential, we use the first equation in~\eqref{eqs:main-lag-evo} while keeping only terms to order $\epsilon^1$, leading to
\be
   [\partial_t^2 + 2H \partial_t]\chi_{,ll}^{(1)} = \frac{3}{2} H_0^2 \Omega_{\rm m0} a^{-3}\chi_{,ll}^{(1)} \,.
\ee
As is well known, this equation can be decomposed with temporal and spatial parts to be solved separately, i.e., $\chi^{(1)}(\fett q,t) = D(t) \Phi^{(1)}(\fett q)$. For the temporal part one directly obtains an ODE that coincides with the one for $D$ as in the Eulerian analysis, while the spatial part together with its normalisation is set by the boundary conditions, yielding
\be \label{eqs:1LPTres}
   \fett \psi^{(1)} = - D(t) \nabq \varphi^{\rm ini} \,,
   \qquad 
   \ddot D + 2H \dot D = \frac{3}{2} H_0^2 \Omega_{\rm m0} a^{-3} D \,.
\ee
To select growing-mode solutions, the ODE should be initialised with $D=D_{\rm ini}(a) = (2/3)\fr +a$ (see app.~\ref{app:asy-slaving}).
The invariant form of the first-order solution~\eqref{eqs:1LPTres} is implicitly assumed in the \BF\ construction with radiation, together with the mass conservation law $1+\delta = 1/J$, i.e., the initial density perturbation is incorporated by invoking $\fett x(a=0) = \fett q - (2/3) \fr \nabq \varphi^{\rm ini}$.

\subsection[Second-order solution in \texorpdfstring{${kr}$}{kr}DDE]{Second-order solution in \texorpdfstring{$\fett{kr}$}{kr}DDE}

Iterating to second order while using the first-order results~\eqref{eqs:1LPTres}, one finds from the last equation in~\eqref{eqs:main-lag-evo} that also the second-order displacement is purely longitudinal, i.e.~$\fett \psi^{(2)} = \nabq \chi^{(2)}(\fett q, t)$. Plugging this into the first of the eqs.~\eqref{eqs:main-lag-evo}, one finds the PDE
\be \label{eq:PDE_2LPT}
  [\partial_t^2 + 2H \partial_t] \chi_{,ll}^{(2)} = \frac{3}{2} H_0^2 \Omega_{\rm m0} a^{-3} \left[\chi_{,ll}^{(2)} - D^2 \mu_2\right] \,,
  \quad\text{with~\,}  
  \mu_2= \frac 1  2 [\varphi_{,ll}^{\rm ini} \varphi_{,mm}^{\rm ini} - \varphi_{,lm}^{\rm ini} \varphi_{,lm}^{\rm ini}] \,.
\ee
Similarly as above, the solution of~\eqref{eq:PDE_2LPT} decomposes into purely temporal and spatial parts. Specifically, for the spatial part one identifies $\fett \nabla_{\fett q}^2\Phi^{(2)} = \mu_2$, while the temporal part, denoted with $E$, is governed by a known ODE (see e.g.\ \cite{1992ApJ...394L...5B,1995PThPh..94.1151M}). The resulting 2LPT solution is then
\be
 \fett \psi^{(2)} = E \nabq \nabla^{-2} \mu_2 \,, \qquad 
 \ddot E + 2H \dot E = \frac{3}{2} H_0^2 \Omega_{\rm m0} a^{-3} \left( E - D^2 \right) \,.
\ee
Again, the general structure of the solution is well known but to our knowledge has not been derived for a $kr$DDE cosmology. Importantly, growing-mode solutions to the ODE are selected by the initial data $E_{\rm ini}(a) =-(2/3)\fr a-(1/2)a^2$ for $\fr \neq0$ and $E_{\rm ini}(a) =-(3/7)a^2$ otherwise (app.~\ref{app:Easy}). This initial data ensures the necessary regularity of the solutions as $a \to 0^+$, ultimately allowing both LPT and \BF\ to be initialised at the Big Bang.

\subsection[Third-order solution and beyond in \texorpdfstring{$kr$}{kr}DDE]{Third-order solution and beyond in \texorpdfstring{$\fett{kr}$}{kr}DDE}

The above procedure carries over to third order and beyond, which we briefly outline here. As is known, the third-order solution in LPT consists of three separate parts reading \cite{1994MNRAS.267..811B,1995A&A...296..575B,Rampf:2012xa}
\begin{align}
    \fett \psi^{(3)} = F_{\rm a} \fett \nabla_{\fett q}^{-1} \Phi^{\rm (3a)} + F_{\rm b}\fett \nabla_{\fett q}^{-1} \Phi^{\rm (3b)} + F_{\rm c} \fett \nabla_{\fett q}^{-1} \times \fett A^{\rm(3c)} \,,
\end{align}
where $\fett \nabla_{\fett q}^{-1} := \nabla_{\fett q}^{-2} \fett \nabla_{\fett q}$, and 
\begin{align}
 	\Phi^{(\rm 3a)}\!=  \det \varphi^{\rm ini}_{,ij}, \quad 
	\Phi^{(\rm 3b)}\!= \frac{1}{2} \left[\Phi^{(2)}_{,ii}\varphi^{\rm ini}_{,jj}-\Phi^{(2)}_{,ij} \varphi^{\rm ini}_{,ij}\right],\quad
	\fett A^{(\rm 3c)}\!=   \nabq \Phi^{(2)}_{,l}\!\times\!\nabq \varphi^{\rm ini}_{,l} ,
\end{align}
while the temporal coefficients are governed by the ODEs
\begin{align} \label{eqs:ODEs3LPT}
    \ddot F_{\rm a}  + 2H \dot F_{\rm a}  = \frac{3}{2} H_0^2 \Omega_{\rm m0} a^{-3} \left( F_{\rm a}  + 2D^3 \right) , \quad 
    \ddot F_{\rm b}  + 2H \dot F_{\rm b}  = \frac{3}{2} H_0^2 \Omega_{\rm m0} a^{-3} \left( F_{\rm b}  + 2ED - 2D^3 \right),
\end{align}
and $\dot F_{\rm c} = E \dot D - D \dot E$. For the considered $kr$DDE model, the early-time cosmological dependence can conveniently be incorporated in $a$-time, which turns the above ODEs into
\begin{align}
    \hat R_{aa} F_{\rm a}
  - \frac{3}{2} \frac{F_{\rm a}+2D^3}{a^2} &= 0, \quad
  \hat R_{aa} F_{\rm b}  - \frac{3}{2} \frac{F_{\rm b}+2ED-2D^3}{a^2} = 0,\quad  
  {F_{\rm c}}' = E D' - D E', 
\end{align}
where $\hat R_{aa}$ is defined in eq.~\eqref{eq:Raa}. Assuming the early-time approximation $f_{\DE} = f_{\DE0}$ and expanding the temporal coefficients about $a=0$, we find for the early-time solutions of these ODEs
\begin{align}
    F_{\rm a}(a) &= 
     \begin{cases}
        (1/3) a^3 + \mathcal O(a^4) ; &\fr =0 \\
        (8/9) \fr^2 a + \fr a^2 + ([5/18]- [16\fk \fr/81])a^3 +\mathcal O(a^4) ; &\fr \neq0
     \end{cases} \label{eq:Fa}  \\
    F_{\rm b}(a) &= 
     \begin{cases}
        -(10/21) a^3 + \mathcal O(a^4) ; & \fr =0 \\
        -(8/9)\fr^2 a -(4/3)\fr a^2 - ([13/27]-[16\fk \fr/81]) a^3  + \mathcal O(a^4) ;    & \fr \neq0
     \end{cases} \\
    F_{\rm c}(a) &= \begin{cases} (1/7) a^3 + \mathcal O(a^4) ;  &  \fr = 0\\
        (4/9)f_{\rm r0}^2 a
  + (1/3) \fr a^2
  + \left( [4/27]
    - [8/81] \fk \fr \right) a^3
  + \mathcal O(a^4) ; & \fr \neq 0
    \end{cases} , \label{eq:Fc}
\end{align}
where we have chosen the integration constants such that $F_{\rm a} = F_{\rm b} = F_{\rm c} =0 = E$ at $a=0$, which is easily rectified if needed. While the solutions for the case $\fr=0$ are well known,  those valid for $\fr \neq 0$ are new to our knowledge. It is interesting to observe that all third-order growth functions acquire linear-in-$a$ contributions in the presence of radiation, rather than the usual cubic scaling. Furthermore, as discussed before, the radiation-dominated expansions are not uniform in $\fr$ and thus do not approach the radiation-free solutions for $\fr \to 0$.  

Equations~\eqref{eq:Fa}--\eqref{eq:Fc} can be used to provide initial data when numerically integrating the ODEs~\eqref{eqs:ODEs3LPT}, and in particular allow the safe 3LPT initialisation at the Big Bang. Finally, if needed, the above considerations can be extended to higher perturbative orders, either by generalising existing explicit solutions (e.g.~\cite{Rampf:2012xa}) or by suitably adapting the all-order recursion relations of refs.~\cite{Matsubara:2015ipa,Schmidt:2020ovm}.

\bibliographystyle{JHEP}
\bibliography{biblio}

\end{document}